\RequirePackage{fix-cm}
\documentclass[twocolumn,epjc3]{svjour3}
\smartqed  % flush right qed marks, e.g. at end of proof
\RequirePackage{graphicx}
\RequirePackage{mathptmx}  % Times fonts
\RequirePackage[numbers,sort&compress]{natbib}
\RequirePackage{tikz}
\usetikzlibrary{positioning,arrows.meta,fit,backgrounds}
\RequirePackage[colorlinks,citecolor=blue,urlcolor=blue,linkcolor=blue]{hyperref}
\PassOptionsToPackage{hyphens}{url}
\newcommand{\met}{E_{\mathrm{T}}^{\mathrm{miss}}}
\newcommand{\ptmiss}{\mathbf{p}_{\mathrm{T}}^{\mathrm{miss}}}
\newcommand{\pt}{p_{\mathrm{T}}}
\newcommand{\HT}{H_{\mathrm{T}}}
\newcommand{\mjj}{m_{jj}}
\newcommand{\rinv}{r_{\mathrm{inv}}}
\newcommand{\doi}[1]{\url{https://doi.org/#1}}

\journalname{Prepared for submission to Eur. Phys. J. C}
\begin{document}
\emergencystretch=3em

\title{Background extrapolation and anomaly detection: non-resonant semi-visible jets in
ATLAS Open Data}

\titlerunning{Background extrapolation and anomaly detection in ATLAS Open Data}

\author{Francis Lance T. Jumawan\thanksref{e1,addr1}
        \and
        Marvin M.   Flores\thanksref{e2,addr1}
}

\thankstext{e1}{e-mail: francis.jumawan@tu-dortmund.de}
\thankstext{e2}{e-mail: mflores@nip.upd.edu.ph; marvin.flores@cern.ch}

\institute{National Institute of Physics, University of the Philippines Diliman, Quezon City,
Philippines \label{addr1}
}

\date{}

\maketitle

\begin{abstract}
We apply the background extrapolation methods of Bai, Mastandrea and Nachman~\cite{Bai:2023yhw} to a search in
real data, using 36.1~fb$^{-1}$ of proton--proton collisions at 13~TeV from ATLAS Open Data
and the event selection of the ATLAS search for non-resonant semi-visible jets.
\textsc{Reweight} learns the ratio of data to simulation and \textsc{Generate} the density of
the data. Both are trained in a zero-lepton control region and extrapolated in missing
transverse momentum into the signal region. The background templates are compared with the data
by a weakly supervised classifier (CWoLa), an autoencoder (AE) and a Wasserstein normalized
autoencoder (WNAE). In a pseudo-signal region of real data, \textsc{Reweight} is close to a perfect
template, while \textsc{Generate} produces a false discovery although it was tuned to close in
the control region. In the signal region, neither the simulation nor \textsc{Reweight} predicts
the normalization, which is set in a control region dominated by multijet production. With
\textsc{Reweight} as template, the data are compatible with the background-only hypothesis for
all three detectors, with global significances of $2.00\,\sigma$ (CWoLa), $1.16\,\sigma$
(autoencoder) and $-0.60\,\sigma$ (normalized autoencoder). Injected $t$-channel
semi-visible-jet signals show that CWoLa is the most sensitive detector in the pseudo-signal
region and the autoencoder in the signal region. Measured as in the original study, the best
detector needs an injected $S/\sqrt{B}$ of about 2.5 to reach a significance of 5, compared
with 0.84 for simulated events. The resulting workflow can be applied to other dark-sector models, starting from truth-level events.
\end{abstract}

\section{Introduction}
\label{sec:intro}

The Standard Model (SM) of particle physics describes the known particles and their
interactions with remarkable precision, but it does not account for dark matter, neutrino
masses or gravity~\cite{Virdee:2016bsm}. Dark sectors that interact with the SM only through a
heavy mediator are a well-motivated class of extensions~\cite{CMS:2024zqs}. If the dark sector
is strongly coupled, dark quarks produced at the LHC shower and hadronize, in analogy with
quantum chromodynamics (QCD), into dark hadrons. Some of them are stable and escape detection,
while others decay back to SM quarks~\cite{Strassler:2006im,Carloni:2010tw}. The signature is a
\emph{semi-visible jet} (SVJ), a jet accompanied by missing transverse momentum $\met$ aligned
with it~\cite{Cohen:2015toa,Cohen:2017pzm}. The invisible fraction $\rinv$ of the dark hadrons
and the mediator mass determine the phenomenology of the signal. When the dark quarks are
pair-produced through a $t$-channel bi-fundamental mediator~\cite{Arina:2020udz}, no resonance
is formed. The ATLAS Collaboration searched for this non-resonant signature with the Run~2
dataset~\cite{ATLAS:2023swa}, and the CMS Collaboration with a supervised classifier and with an anomaly detection (AD)
algorithm based on a normalized autoencoder~\cite{CMS-PAS-EXO-24-010,Eble:2025thesis}.

The signal is not localized in any variable, so the sideband methods developed for resonant
AD~\cite{Andreassen:2020nkr,Hallin:2021wme,Golling:2022nkl} do not apply, and background
estimates from simulation are limited by its modelling of the tails in which new physics is
expected~\cite{Kasieczka:2020pil}. Bai, Mastandrea and Nachman~\cite{Bai:2023yhw} proposed to
learn the background in a control region (CR), conditioned on context variables $m$, and to
extrapolate it in $m$ into the signal region (SR). Their \textsc{Reweight} method corrects the
simulation with a data-to-simulation likelihood ratio learned in the CR, and their
\textsc{Generate} method samples the features from a normalizing flow trained on CR data. A
classifier trained without labels (CWoLa)~\cite{Metodiev:2017vrx} then separates SR data from
the background model. Using simulated (\textsc{Delphes}~\cite{deFavereau:2013fsa}) events, their
\textsc{Reweight} enhanced a signal with an initial significance $S/\sqrt{B}=0.84$ to the
$5\sigma$ discovery threshold.

A different approach to AD learns only what background looks like. An autoencoder (AE) trained
on background-dominated data assigns a large reconstruction error to events it has not
seen~\cite{Farina:2018fyg,Heimel:2018mkt}. Normalized
autoencoders~\cite{Yoon:2021nae,Dillon:2022mkq} turn the reconstruction error into a properly
normalized density, so that the AE cannot reconstruct inputs outside the training distribution
well. The Wasserstein normalized autoencoder (WNAE) of
Refs.~\cite{Eble:2025thesis,CMS:2025wnae} was developed for the CMS search for non-resonant
SVJs. An AE needs no background template for training, but it does not measure a likelihood
ratio between data and background, and what it finds anomalous depends on its training.

This paper uses the \textsc{Reweight} and \textsc{Generate} methods of Ref.~\cite{Bai:2023yhw}
in an analysis setting, using real collision data, the event selection and control regions of
an existing search, and an imperfect simulation. Their third method, \textsc{Morph}, which maps
simulated events to data with normalizing flows, combines elements of the other two: it starts
from simulation, like \textsc{Reweight}, and learns a density with a flow, like
\textsc{Generate}. It is not studied here because it requires large training sets in the
CR~\cite{Bai:2023yhw}. In addition, we compare the
weakly supervised CWoLa classifier for AD against an AE and a WNAE, where all three methods use
the same data, the same background templates, and the same statistical test.

The analysis uses 36.1~fb$^{-1}$ of proton--proton collisions at $\sqrt{s}=13$~TeV recorded by
the ATLAS detector~\cite{ATLAS:2008xda} in 2015 and 2016 and released as Open
Data~\cite{ATLAS:OpenData2015,ATLAS:OpenData2016}, processed from the DAOD\_PHYSLITE files with
the event selection of the ATLAS search~\cite{ATLAS:2023swa}. Following
Ref.~\cite{Bai:2023yhw}, the CR is the complement of the SR in $(\met,\HT)$ within the
zero-lepton preselection, and the background is extrapolated in $\met$ into the SR. To validate
the extrapolation, the full analysis is repeated in a \emph{pseudo-SR} at intermediate $\met$,
where the data are dominated by the background. The signal is a grid of 54 $t$-channel SVJ
models generated with the ATLAS job options. Their detector response is derived from the Open
Data simulation.

Section~\ref{sec:data} describes the data and the simulated samples, Sect.~\ref{sec:selection}
the event selection, and Sect.~\ref{sec:method} the background models, anomaly detectors and
statistical procedures. The results are presented in Sect.~\ref{sec:results} and discussed in
Sect.~\ref{sec:discussion}. Section~\ref{sec:conclusion} concludes and lists the limitations of
the analysis.

\section{Data and simulated samples}
\label{sec:data}

\subsection{ATLAS Open Data}
\label{sec:opendata}

The data are proton--proton collisions at $\sqrt{s}=13$~TeV recorded by ATLAS in 2015 and 2016,
released for research in the DAOD\_PHYSLITE format after reprocessing with Athena
Release~22~\cite{ATLAS:OpenData2015,ATLAS:OpenData2016,ATLAS:2024software}. Only luminosity
blocks in the Good Run List of the release are used~\cite{ATLAS:2019dq}. Luminosity blocks in
which more than half of the events carry a liquid-argon, Tile or SCT error flag are removed
together with their luminosity (0.15~fb$^{-1}$), and the event-level error flags are applied in
addition. The integrated luminosity is 36.1~fb$^{-1}$~\cite{ATLAS:2022hro}.

Events are recorded by the lowest unprescaled $\met$ trigger of each data-taking period. The
trigger calculates $\met$ from calorimeter information, so muons are invisible to it. In
simulation each trigger decision is weighted by the fraction of the luminosity collected with
that trigger. Above the offline requirement of $\met>250$~GeV, the trigger efficiency is on its
plateau.

\subsection{Simulated SM background}
\label{sec:mc}

Simulated SM processes from the MC20a campaign are used
(Table~\ref{tab:mc})~\cite{ATLAS:OpenDataMCEW,ATLAS:OpenDataMCQCD,ATLAS:OpenDataMCTop}. Each
event is weighted by $\sigma\,\epsilon_{\mathrm{filter}}\,k\,L/\sum w$ and by a pile-up weight,
where $\sigma$ is the cross section, $\epsilon_{\mathrm{filter}}$ the generator filter
efficiency, $k$ the $k$-factor, $L$ the integrated luminosity and $\sum w$ the sum of generator
weights.

\begin{table}
\caption{Simulated SM background samples (MC20a)}
\label{tab:mc}
\begin{tabular*}{\columnwidth}{@{\extracolsep{\fill}}lll@{}}
\hline\noalign{\smallskip}
Process & Generator & Shower \\
\noalign{\smallskip}\hline\noalign{\smallskip}
$W$+jets ($e\nu,\mu\nu,\tau\nu$) & \textsc{Sherpa} 2.2.11~\cite{Sherpa:2019gpd} & \textsc{Sherpa} \\
$Z$+jets ($\nu\nu,\mu\mu,ee$) & \textsc{Sherpa} 2.2.11 & \textsc{Sherpa} \\
$Z(\to\tau\tau)$+jets & \textsc{Sherpa} 2.2.14 & \textsc{Sherpa} \\
Diboson (semileptonic) & \textsc{Sherpa} 2.2.11 & \textsc{Sherpa} \\
$t\bar{t}$ & \textsc{Powheg Box} v2~\cite{Alioli:2010xd} & \textsc{Pythia} 8~\cite{Sjostrand:2014zea} \\
Single top ($s$, $t$, $Wt$) & \textsc{Powheg Box} v2 & \textsc{Pythia} 8 \\
Multijet (JZ2--JZ12) & \textsc{Pythia} 8 & \textsc{Pythia} 8 \\
\noalign{\smallskip}\hline
\end{tabular*}

\end{table}

\subsection{Signal model}
\label{sec:signal}

Semi-visible jets are the signature on which Bai et al.~\cite{Bai:2023yhw} demonstrated their
methods. In their signal, a heavy $Z'$ boson decays into a pair of dark quarks, which shower
and hadronize into dark pions and dark rho mesons. Their main benchmark has a $Z'$ mass of
4~TeV and an invisible fraction of $\rinv=1/3$, and masses of 2 and 3~TeV are also studied.
Although the $Z'$ is a resonance, the invisible dark hadrons carry away part of its energy and
smear its peak in the dijet mass. The value $\rinv=1/3$ was chosen so that the signal is no
longer clearly resonant. A signal without a resonance in its production is a more direct test
of methods designed for non-resonant searches. We therefore use the $t$-channel SVJ
model~\cite{Cohen:2017pzm,ATLAS:2023swa}, in which the dark quarks are pair-produced through
the exchange of a scalar bi-fundamental mediator. This mediator $\Phi$ couples SM quarks to
dark quarks $\chi$, which shower and hadronize in a Hidden
Valley~\cite{Strassler:2006im,Carloni:2010tw} into pseudoscalar dark pions and vector dark rho
mesons. A fraction $\rinv$ of the dark hadrons is stable. Events were generated with
\textsc{MadGraph5\_aMC@NLO}~\cite{Alwall:2014hca} and \textsc{Pythia}~8 using the ATLAS job
options of Ref.~\cite{ATLAS:2023swa}, for 54 points: $m_\Phi$ from 1 to 5~TeV in steps of
500~GeV and $\rinv\in\{0.1,0.2,0.4,0.6,0.8,0.9\}$, with 60,000 events each. The cross sections
are taken from the generator. Their uncertainty, estimated from the spread between the six
independent generation jobs of each point, is between 0.2\% and 3.2\%.

The signal is not simulated with \textsc{Geant4}. A \textsc{Rivet}~\cite{Bierlich:2019rhm}
routine stores the truth objects of each event with the definitions of the truth containers in
PHYSLITE: anti-$k_t$ $R=0.4$ jets~\cite{Cacciari:2008gp}, groomed anti-$k_t$ $R=1.0$ jets with
their $N$-subjettiness~\cite{Thaler:2010tr}, the invisible and unclustered momentum and the
prompt leptons. The detector response is measured on PHYSLITE files of the Open Data
simulation, which contain both the truth and the reconstructed objects: each truth jet is
replaced by the reconstructed partner of one of its nearest matched simulated jets, in $\pt$,
$|\eta|$ and flavour and, for large-$R$ jets, in substructure. Leptons are kept with flat
efficiencies. The $\met$ soft term and the pile-up jets are drawn from the simulation, and
$\met$ is rebuilt from the smeared objects. Applied to simulated events that were not used to
measure it, the response reproduces the reconstructed $Z(\to\nu\nu)$+jets yield within 2\% in a
loose selection and 4\% in the SR. Over all simulated samples and before any event selection,
it reproduces the $\pt$, mass and substructure of the leading large-$R$ jets with
Kolmogorov--Smirnov distances~\cite{Smirnov:1948ks} below 0.015. The output has the format of
the data skim, so the same selection code is applied to data, background and signal.

\section{Event selection}
\label{sec:selection}

\subsection{Physics objects}
\label{sec:objects}

Small-$R$ jets are the particle-flow jets of PHYSLITE, reconstructed with the anti-$k_t$
algorithm with $R=0.4$~\cite{Cacciari:2008gp}. Signal jets have $\pt>30$~GeV and
$|\eta|<2.8$; those with $\pt<60$~GeV and $|\eta|<2.4$ must pass the jet-vertex-tagger
requirement~\cite{ATLAS:2015jvt}. $b$-jets are signal jets with $|\eta|<2.5$ identified by the
DL1dv01 tagger~\cite{ATLAS:2020dl1,ATLAS:2022ftag} with the discriminant
$D_b=\ln[p_b/(f_c p_c+(1-f_c)p_u)]\geq1.42$ and $f_c=0.08$. $\HT$ is the scalar sum of the
signal-jet $\pt$.

Large-$R$ jets are the groomed anti-$k_t$ $R=1.0$ jets of PHYSLITE with $\pt>100$~GeV and
$|\eta|<2.0$. The two leading ones in $\pt$ define the dijet mass $\mjj$ and the
$N$-subjettiness ratios $\tau_{21}=\tau_2/\tau_1$ and $\tau_{32}=\tau_3/\tau_2$
(winner-take-all axes)~\cite{Thaler:2010tr}. An undefined ratio (vanishing denominator) is
replaced by a value drawn uniformly from $[-0.10,-0.01]$, outside the physical range, so that
the event remains usable.

Electrons have $\pt>7$~GeV, $|\eta|<2.5$ outside $1.37<|\eta|<1.52$, the tight likelihood
identification and loose isolation. Muons have $\pt>7$~GeV, $|\eta|<2.5$, the medium
identification and tight isolation. Hadronically decaying $\tau$ leptons~\cite{ATLAS:2022aip}
are candidates with $\pt>20$~GeV and $|\eta|<2.5$ that pass the medium working point of the jet
discrimination based on a DeepSet network~\cite{Zaheer:2017deepsets}, as stored in
PHYSLITE~\cite{ATLAS:OpenDataVariables}. Overlap removal follows Ref.~\cite{ATLAS:2023swa},
with electrons within $\Delta R<0.01$ of a muon taken to share its track.

The missing transverse momentum is rebuilt from the selected objects,
\begin{equation}
\ptmiss = -\sum_{\mathrm{electrons}}\mathbf{p}_{\mathrm{T}}
          -\sum_{\mathrm{jets}}\mathbf{p}_{\mathrm{T}}
          +\mathbf{p}_{\mathrm{T}}^{\mathrm{soft}},
\label{eq:met}
\end{equation}
with the jets of the ``Tight'' working point~\cite{ATLAS:2018met} and the track-based soft
term. Muons are not included, so they are invisible in every region, as for the trigger and as
in Ref.~\cite{ATLAS:2023swa}.

\subsection{Event cleaning}
\label{sec:cleaning}

Events must have a primary vertex and pass the LooseBad jet cleaning. Non-collision background
is removed by requiring a leading-jet charged fraction
$f_{\mathrm{ch}}=\sum\pt^{\mathrm{track}}/\pt\geq0.02$ for $|\eta|<2.4$. Four Tile calorimeter
modules were not operational for part of 2015 and 2016; jets pointing at them are mismeasured
and create $\met$ aligned with a jet, exactly the SVJ signature. As in
Ref.~\cite{ATLAS:2023swa}, events with a signal jet pointing at one of these modules are
rejected, in data, background simulation and signal. The Open Data do not record which modules
were disabled in which runs, so the four modules were identified in the data, as narrow
excesses in the $(\eta,\phi)$ distribution of the jet closest to $\ptmiss$, and are vetoed in
all runs. The veto removes 15\% of the data events that pass the cleaning.

\subsection{Preselection and regions}
\label{sec:regions}

The preselection requires the trigger, $\met>250$~GeV, at least two signal jets with a
leading-jet $\pt>250$~GeV, at least two large-$R$ jets, $N_b\leq1$, at least one signal jet
with $\Delta\phi(j,\ptmiss)<2.0$, so that $\met$ is aligned with a jet, and no hadronic $\tau$
candidate. The zero-lepton (0L) preselection also vetoes electrons and muons.
Table~\ref{tab:yields} defines the regions. The SR requires $\met>600$~GeV and $\HT>600$~GeV in
the 0L preselection, and CR0L is its complement in the $(\met,\HT)$ plane, as in
Ref.~\cite{Bai:2023yhw}. The multijet validation region VR$_{\mathrm{MJ}}$ has
$250<\met\leq300$~GeV. The leptonic CRs of the ATLAS search, CR1L, CR1L1B and CR2L, are
enriched in $W$+jets, top-quark and $Z$+jets events, respectively, and require $\met>600$~GeV
and $\HT>600$~GeV. Their R5 versions, with $\met>300$~GeV, provide more events for the
normalization of the simulation.

The selection follows Ref.~\cite{ATLAS:2023swa} where PHYSLITE and the analysis allow it. The
trigger, the jet and $\met$ definitions, the kinematic requirements and the treatment of muons
are the same. The largest difference is the requirement of two large-$R$ jets, which the
features of this analysis need. It removes events in which a single hard jet recoils against
$\met$, mostly $Z(\to\nu\nu)$+jets, so the event yields here are not those of
Ref.~\cite{ATLAS:2023swa} scaled to the integrated luminosity. Further differences are the Tile
veto in all runs, the $b$-tagger and the approximations of the non-collision cleaning and of
the overlap removal that PHYSLITE requires.

\begin{table*}
\caption{Regions and event yields. The leptonic CRs require $\met>600$~GeV and $\HT>600$~GeV,
and their R5 versions $\met>300$~GeV and $\HT>600$~GeV; OS denotes two opposite-charge muons
and $Z$ the window $66<m_{\mu\mu}<116$~GeV. The simulation is normalized to the integrated
luminosity; the last six columns give its composition}
\label{tab:yields}
\footnotesize
\setlength{\tabcolsep}{3pt}
\begin{tabular*}{\textwidth}{@{\extracolsep{\fill}}llrrrrrrrrr@{}}
\hline\noalign{\smallskip}
Region & Definition & Data & Sim. & Data/Sim. & $Z$+jets & $W$+jets & $t\bar{t}$ & Single top & Diboson & Multijet \\
\noalign{\smallskip}\hline\noalign{\smallskip}
SR & 0L, $\met>600$, $\HT>600$ & 2,483 & 2,836 & 0.876 & 934 & 831 & 310 & 36 & 107 & 619 \\
CR0L & 0L preselection $\setminus$ SR & 161,998 & 213,301 & 0.759 & 25,985 & 29,455 & 10,685 & 1,459 & 1,924 & 143,792 \\
VR$_{\mathrm{MJ}}$ & 0L, $250<\met\leq300$, $\HT>600$ & 66,464 & 89,823 & 0.740 & 5,411 & 7,617 & 3,796 & 429 & 495 & 72,075 \\
\noalign{\smallskip}
CR1L & $1\mu$, $N_b=0$ & 1,135 & 1,145 & 0.992 & 40 & 983 & 47 & 10 & 58 & 6 \\
CR1L1B & $1\mu$, $N_b=1$ & 360 & 387 & 0.930 & 6 & 151 & 174 & 43 & 12 & 1 \\
CR2L & $2\mu$ (OS, $Z$), $N_b=0$ & 103 & 86 & 1.195 & 79 & 0 & 2 & 1 & 5 & 0 \\
\noalign{\smallskip}
CR1L (R5) & $1\mu$, $N_b=0$, $\met>300$ & 13,357 & 13,859 & 0.964 & 610 & 11,471 & 1,006 & 137 & 531 & 104 \\
CR1L1B (R5) & $1\mu$, $N_b=1$, $\met>300$ & 5,996 & 6,488 & 0.924 & 105 & 1,689 & 3,948 & 534 & 113 & 99 \\
CR2L (R5) & $2\mu$ (OS, $Z$), $N_b=0$, $\met>300$ & 1,071 & 997 & 1.075 & 931 & 1 & 18 & 2 & 45 & 0 \\
\noalign{\smallskip}\hline
\end{tabular*}

\end{table*}

\subsection{Data, simulation and process normalization}
\label{sec:norm}

The leptonic CRs fix the normalization of the electroweak backgrounds. A simultaneous fit of
normalization factors for $W$+jets, top-quark and $Z$+jets production to the three R5 CRs gives
$\mu_W=0.96\pm0.01$, $\mu_{\mathrm{top}}=0.90\pm0.02$ and $\mu_Z=1.08\pm0.04$, which are
applied to the simulation. As a check that these factors also hold at the $\met$ of the SR, the
same fit in the leptonic CRs with $\met>600$~GeV, which contain only 1,135 data events in CR1L,
360 in CR1L1B and 103 in CR2L, gives factors that agree with these within about one standard
deviation. In the 0L regions, where multijet production dominates the simulation (67\% of CR0L
and 80\% of VR$_{\mathrm{MJ}}$), the data are about 25\% below the simulation: the ratio of
data to simulation is 0.76 in CR0L and 0.74 in VR$_{\mathrm{MJ}}$. In the SR, where
$Z(\to\nu\nu)$+jets (33\%) and $W$+jets (29\%) dominate and multijet production is 22\%, it is
0.88. After the $\mu$ factors, a single factor $k_{\mathrm{CR}}$, the ratio of the number of
data events to the weighted number of simulated events in the CR used for training (CR$_g$,
Sect.~\ref{sec:geometry}), normalizes the simulation: $k_{\mathrm{CR}}=0.760$ in the nominal
and 0.766 in the pseudo-SR geometry.

\section{Analysis method}
\label{sec:method}

\subsection{Analysis workflow}
\label{sec:workflow}

\begin{figure*}
\centering
\begin{tikzpicture}[
  node distance=5mm and 5mm,
  box/.style={draw, rounded corners=2pt, align=center, font=\scriptsize, minimum height=11mm,
              text width=27mm},
  bkg/.style={box, fill=blue!6},
  sig/.style={box, fill=red!7},
  arr/.style={-{Stealth[length=2mm]}, semithick}]

% background side
\node[bkg] (skim) {ATLAS Open Data\\ and SM simulation\\ (PHYSLITE)};
\node[bkg, right=of skim] (sel) {Event selection,\\ cleaning, regions};
\node[bkg, right=of sel] (prep) {Normalization in\\ the leptonic CRs\\
  ($\mu_W,\mu_{\mathrm{top}},\mu_Z$)};
\node[bkg, right=of prep] (tmpl) {SR templates:\\ simulation,\\ \textsc{Reweight}, \textsc{Generate}};
\node[bkg, right=of tmpl] (ad) {Closure test and\\ test of the SR data:\\ CWoLa, AE, WNAE};

% signal side
\node[sig, below=14mm of skim] (gen) {Signal model:\\ truth-level events\\ (HepMC)};
\node[sig, right=of gen] (riv) {\textsc{Rivet} truth objects\\ and detector response};
\node[sig, right=of riv] (ssel) {Same event selection,\\ yields, contamination\\ of the CR};
\node[sig, right=of ssel] (score) {Fixed scores:\\ AUC, upper limits};
\node[sig, right=of score] (inj) {Signal injection,\\ CWoLa retrained};

\draw[arr] (skim) -- (sel);
\draw[arr] (sel) -- (prep);
\draw[arr] (prep) -- (tmpl);
\draw[arr] (tmpl) -- (ad);
\draw[arr] (gen) -- (riv);
\draw[arr] (riv) -- (ssel);
\draw[arr] (ssel) -- (score);
\draw[arr] (score) -- (inj);

% what the signal side takes from the background side
\draw[arr, dashed] (skim.south east) -- node[right, font=\scriptsize, align=left, pos=0.45]
  {response measured\\ on simulation} (riv.north west);
\draw[arr, dashed] (tmpl.south) -- (score.north west);
\draw[arr, dashed] (ad.south west) -- (score.north east);
\draw[arr, dashed] (ad.south) -- (inj.north);

\begin{scope}[on background layer]
\node[fit=(skim)(ad), draw=blue!40, dashed, rounded corners, inner sep=2.5mm,
  label={[font=\scriptsize\itshape, text=blue!60!black]above:background side: run once,
  independent of the signal}] {};
\node[fit=(gen)(inj), draw=red!40, dashed, rounded corners, inner sep=2.5mm,
  label={[font=\scriptsize\itshape, text=red!60!black]below:signal side: repeated for each
  model}] {};
\end{scope}
\end{tikzpicture}
\caption{Workflow of the analysis. The background side (top) is run once for the SR, and its
templates, anomaly detectors and score thresholds are stored. The signal side (bottom) is
repeated for each signal model; the signal injection is done for three benchmark models. Dashed
arrows show what the signal side takes from the background side}
\label{fig:workflow}
\end{figure*}
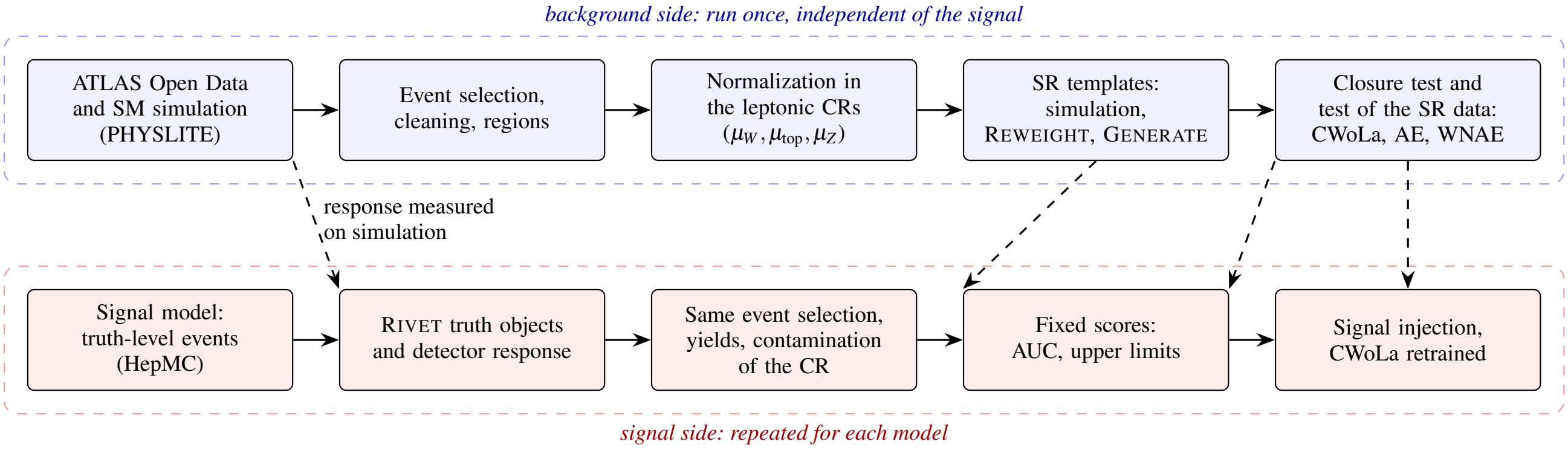

Figure~\ref{fig:workflow} shows the workflow of the analysis, which has four steps. First,
\textsc{Reweight} and \textsc{Generate} are trained in the CR and extrapolated into the SR,
which gives two background templates in addition to the simulation. Second, each template is
compared with held-out CR data in a closure test. Third, CWoLa, the AE and the WNAE are used to
test whether the SR data are compatible with each template. Fourth, the sensitivity to the
signal models is determined from the fixed scores, signal injections and upper limits. The
background estimate and the tests are validated in the pseudo-SR before the SR is examined.

The first three steps do not depend on the signal and are run once. A tool that tests other
dark-sector models against the stored templates, anomaly detectors and score thresholds of this
analysis, starting from truth-level events in the HepMC format~\cite{Buckley:2020hepmc3}, is
available at \url{https://github.com/sherkaicode/opendata-svj-recast}.

\subsection{Features, context and region geometry}
\label{sec:geometry}

\begin{figure}
\centering
\includegraphics[width=\columnwidth]{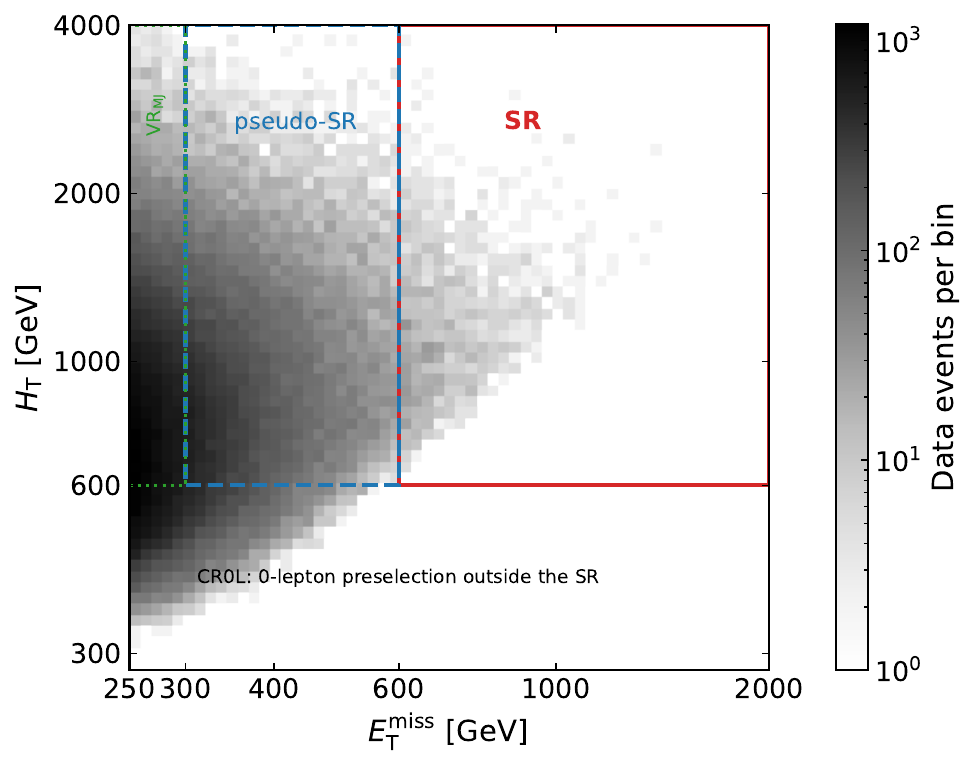}
\caption{Data in the 0L preselection in the $(\met,\HT)$ plane, with the SR (solid), the
pseudo-SR (dashed) and VR$_{\mathrm{MJ}}$ (dotted). In the nominal geometry the background
models are trained on everything outside the SR (CR0L); in the pseudo-SR geometry on everything
outside $\met>300$~GeV, $\HT>600$~GeV}
\label{fig:geometry}
\end{figure}

As in Ref.~\cite{Bai:2023yhw}, each event is described by the context $m=(\met,\HT)$ and the
features
\begin{equation}
x = \left(\mjj,\ \tau_{21}^{j_1},\ \tau_{32}^{j_1},\ \tau_{21}^{j_2},\ \tau_{32}^{j_2}\right),
\label{eq:features}
\end{equation}
where $\mjj$ is the invariant mass of the two leading large-$R$ jets $j_1$ and $j_2$. The
analysis is carried out in two geometries, shown in Fig.~\ref{fig:geometry}. In both, the
training region CR$_g$ is the part of the 0L preselection $P$ outside a box SR$_g$ in the
context:
\begin{itemize}
\item \textbf{Nominal}: SR$_g$ is the SR, $\met>600$~GeV, $\HT>600$~GeV, and CR$_g$ is CR0L.
\item \textbf{Pseudo-SR}: SR$_g$ has $300<\met\leq600$~GeV, $\HT>600$~GeV, and
CR$_g=P\setminus\{\met>300~\mathrm{GeV},\ \HT>600~\mathrm{GeV}\}$, so that the true SR is not
used at all.
\end{itemize}
The pseudo-SR contains 58,850 data events. For mediator masses of 2.5~TeV and above, the signal
models of Sect.~\ref{sec:signal} contribute at most $S/\sqrt{B}=0.24$ there, while lighter
mediators would produce large excesses in the SR itself (Sect.~\ref{sec:res-grid}). It plays
the role of a validation region for the entire chain: the background is extrapolated in $\met$
from CR$_g$ into SR$_g$ exactly as in the nominal geometry, but the data in SR$_g$ are known to
be background. The signal contamination of the training region is measured by
$r=(S/N)_{\mathrm{CR}_g}/(S/N)_{\mathrm{SR}_g}$, where $S$ is the signal and $N$ the data
yield.

Sanity cuts remove events with $\met>2$~TeV, $\HT>4$~TeV or $\mjj>10$~TeV, so that a few
extreme events do not set the range of the scaled inputs (1 data event in the SR). Applied to
the signal, these requirements remove up to 31\% of the SR events of mediators heavier than
2~TeV (largest loss at $m_\Phi=3.5$~TeV), mostly through $\HT$, which weakens their limits. The
simulation is normalized as described in Sect.~\ref{sec:norm}. All seven variables ($m$ and $x$) are scaled
linearly to $[-2.5,2.5]$ with the minimum and maximum of the simulation, without clipping.
CR$_g$ is split at random into a training set (80\%) and a held-out test set (20\%), with the
same fractions of data and simulation in both; the test set is used only for the closure tests.

\subsection{Background models}
\label{sec:bkg}

\paragraph{\textsc{Reweight}} A classifier $f(x,m)$ is trained on the CR$_g$ training set to
separate data (label 1) from simulation (label 0, with the signed simulation weights), with the
two classes given equal total weight. Its output approximates the likelihood ratio
\begin{equation}
w(x,m) = \frac{f(x,m)}{1-f(x,m)} \approx
\frac{p_{\mathrm{data}}(x,m)}{p_{\mathrm{sim}}(x,m)},
\label{eq:rw}
\end{equation}
which is applied as an event weight to the simulation in SR$_g$. \textsc{Reweight} assumes that
this ratio, learned for $m$ in CR$_g$, extrapolates smoothly into SR$_g$.

\paragraph{\textsc{Generate}} A masked autoregressive flow
(MAF)~\cite{Papamakarios:2017tec,Germain:2015made} with rational-quadratic spline
transformations~\cite{Durkan:2019nsq} learns the conditional density $p_{\mathrm{data}}(x|m)$ of CR$_g$ data. The background in SR$_g$ is sampled as
\begin{equation}
p_{\mathrm{bkg}}(x,m) = p_{\mathrm{data}}(x|m)\; w(m)\; p_{\mathrm{sim}}(m),
\label{eq:gen}
\end{equation}
using the context of each simulated SR$_g$ event, a feature vector drawn from the flow, and the
context weight $w(m)=g(m)/(1-g(m))$ of a classifier $g(m)$ trained like \textsc{Reweight} on
the context only. \textsc{Generate} assumes that $p_{\mathrm{data}}(x|m)$ extrapolates into
SR$_g$.

\paragraph{Training} All networks are implemented in PyTorch~\cite{Paszke:2019pytorch} and
trained with Adam~\cite{Kingma:2014adam}; the flows use \texttt{nflows}~\cite{nflows}. Each
classifier and flow is trained on a random 2/3 of its training data and each autoencoder on a
random 80\%; the epoch with the lowest loss on the remaining events is kept. Events with a
weight above $\langle w\rangle+3\sigma_w$ are removed, as in Ref.~\cite{Bai:2023yhw}. Ensembles
of independently initialized and split models are trained. For \textsc{Reweight} the event
weight is the ensemble mean; for \textsc{Generate} each member produces its own sample. The
ensemble spread enters the uncertainty of the prediction. The nominal simulation, normalized
but not reweighted, serves as a third template.

\paragraph{Choice of hyperparameters} The hyperparameters of \textsc{Reweight} and
\textsc{Generate} (Table~\ref{tab:hyper}) were chosen such that each template closes in CR$_g$,
using only the CR$_g$ training set of the pseudo-SR geometry. The area under the receiver
operating characteristic curve (AUC) of the CWoLa classifier (Sect.~\ref{sec:cwola}) between
held-out training data and the template is 0.509 for \textsc{Reweight} and 0.506 for
\textsc{Generate}, and 0.498 (0.483--0.505, 16th--84th percentiles) for a perfect template at
the same sample size. The AE and WNAE follow the model of Ref.~\cite{Eble:2025thesis},
including the parameters of its Markov chain, adapted to the five features and conditioned on
the context (Sect.~\ref{sec:ae}).

\begin{table*}
\caption{Architectures and hyperparameters of the background models and anomaly detectors}
\label{tab:hyper}
\begin{tabular}{@{}p{0.17\textwidth}p{0.79\textwidth}@{}}
\hline\noalign{\smallskip}
Model & Architecture and training \\
\noalign{\smallskip}\hline\noalign{\smallskip}
\textsc{Reweight} classifier & 3 hidden layers of 100 ReLU units, batch size 512, learning rate
0.001, at most 50 epochs, patience 5, 5 members \\
Context weights $w(m)$ & 3 hidden layers of 100 units, batch size 512, learning rate 0.001 \\
\textsc{Generate} (MAF) & 8 rational-quadratic spline blocks (8 bins) of 128 units, batch size
1024, learning rate 0.001 with cosine decay, at most 150 epochs, patience 150, 5 members;
logarithm of $\mjj$ and logit of the $\tau$ ratios as preprocessing; values outside $\pm2.75$
are drawn again \\
CWoLa & 3 hidden layers of 64 units, batch size 512, learning rate 0.001; 5 runs for the AUC;
5 folds with 20 classifiers each, averaged over 10 fold assignments (injection: 5 folds with 20
classifiers each, one assignment, 10 repetitions) \\
AE & encoder and decoder with 5 hidden layers of 32 units each, latent dimension 3, mean
squared error, learning rate 0.001, at most 100 epochs \\
WNAE & as AE, with the $W_1$ loss, learning rate 0.0003, gradient clipping at 1.0,
$N_{\mathrm{MCMC}}=10$, $T=0.063$, $\sigma=0.22$, $\lambda=0.0242$, at most 300 epochs, 5
members \\
\noalign{\smallskip}\hline
\end{tabular}

\end{table*}

\subsection{Weakly supervised classifier (CWoLa)}
\label{sec:cwola}

A classifier $D(x)$ is trained to separate data (label 1) from a background template (label 0,
with its weights, classes balanced), using only the features $x$. If the template describes the
data, the AUC is 1/2. A signal fraction $\mu$ in the data raises it to
$1/2+\mu\,(\mathrm{AUC}_{\mathrm{sig\,vs\,bkg}}-1/2)$~\cite{Metodiev:2017vrx}. An imperfect
template also raises it, so the classifier is first applied in the held-out CR$_g$ test set
(\emph{closure test}). The AUC is a weighted Mann--Whitney statistic~\cite{Mann:1947whitney}
with signed weights. The non-closure defines a relative uncertainty of the template,
\begin{equation}
\sigma_{\mathrm{NC}} = 2\,\left|\mathrm{AUC}_{\mathrm{CR}} - \frac{1}{2}\right|.
\label{eq:snc}
\end{equation}
The AUC expected for a perfect template is obtained by comparing pseudo-data drawn from the
simulation with an independent part of the simulation, at the data sample size. In SR$_g$,
every event receives an out-of-fold score from a $k$-fold scheme with 5 folds, so that no event
is scored by a classifier that was trained on it. The score is the average of 20 classifiers
trained on the other folds with different initializations, validation splits and batch orders.
With one assignment of the events to folds, the result of the test still changes with the
seeds, by a standard deviation of 0.61 in $Z_{\mathrm{glob}}$ (Sect.~\ref{sec:disc-ad}). The
out-of-fold scores are therefore averaged over 10 independent assignments, each with its own
seeds: every score is the average of $10\times20$ classifiers, none of which was trained on the
event.

\subsection{Autoencoders}
\label{sec:ae}

The AE and the WNAE share one conditional architecture (Table~\ref{tab:hyper}): the encoder
maps the features $x$ and the context $m$ to a three-dimensional latent space, and the decoder
maps the latent vector and $m$ back to $x$. The energy of an event, its reconstruction error
$E(x|m)=\|x-\hat{x}\|^2/5$, is the anomaly score. Both are trained on the CR$_g$ data only
(129,547 events in the nominal and 82,467 in the pseudo-SR geometry), without a background
template. The AE minimizes the mean energy of the training data. The
WNAE~\cite{Eble:2025thesis}, a normalized autoencoder~\cite{Yoon:2021nae,Dillon:2022mkq}, is
trained so that the data have low energy and the rest of the feature space high energy: its
loss is the Wasserstein-1 distance between the training data and negative samples drawn from
the model by Langevin dynamics (temperature $T$, step size $\lambda$, noise $\sigma$,
$N_{\mathrm{MCMC}}$ steps; Table~\ref{tab:hyper}). This prevents the AE failure mode of
reconstructing anomalies well.

The WNAE training depends strongly on the random seed, so its score is the geometric mean of
$E_k(x|m)/\tilde{E}_k$ over 5 trainings, where $\tilde{E}_k$ is the median energy of member $k$
on the training data; the plain AE is trained once. As for CWoLa, the thresholds of the test
are taken from a background template (Sect.~\ref{sec:stats}), so that the three anomaly
detectors differ only in the score.

\subsection{Test of the background-only hypothesis}
\label{sec:stats}

Anomalous events are selected with thresholds $t_\epsilon$ on the score, defined as the
$(1-\epsilon)$ weighted quantile of the template scores, at
$\epsilon\in\{20,10,5,3,2,1,0.5,0.1\}\%$. The expected number of data events above $t_\epsilon$
is $b=\epsilon_{\mathrm{tmpl}}(t_\epsilon)\,N_{\mathrm{data}}$, so the normalization of SR$_g$
is taken from the data and only the shape of the score distribution is tested. The uncertainty
of $b$ combines in quadrature the statistical uncertainty of the template, the spread of the
ensemble members at fixed threshold, and the non-closure $\sigma_{\mathrm{NC}}b$ of
Eq.~(\ref{eq:snc}) for that template. The local $p$-value for observing at least $n$ events is
computed with the hybrid method of Cousins and Highland~\cite{Cousins:1991qz} and converted
into a one-sided significance $Z_{\mathrm{loc}}$. The global $p$-value for the scan over the
nested working points comes from 200,000 pseudo-experiments in which the expectations at all
working points are fluctuated coherently and Poisson counts are drawn in the disjoint score
intervals~\cite{Gross:2010qma}; its test statistic is the largest asymptotic
significance~\cite{Cowan:2010js}.

\subsection{Signal sensitivity and injection}
\label{sec:inj}

\paragraph{Fixed-score sensitivity} The AE and WNAE are trained without signal, so their scores
can be computed for any signal model without retraining: the signal events of every model pass
through the same selection and are scored, and the AUC of the signal against the
\textsc{Reweight} template measures how well the score separates them. The CWoLa classifiers of
the background-only test, also trained without signal, are applied in the same way
(Sect.~\ref{sec:lim-method}); for them the AUC and the upper limits are given. The expected
sensitivity follows from the counts at each working point,
\begin{equation}
n=\mu s_\epsilon+\epsilon B, \qquad \hat{b}=\epsilon\,(B+\mu S),
\label{eq:fixedscore}
\end{equation}
where $n$ is the number of data events above the threshold, $\hat{b}$ the number expected by
the test, $\mu$ the signal strength, $S$ the signal yield in the SR, $s_\epsilon$ the part of
it above the threshold, $\epsilon$ the fraction of the background above it, and $B$ the number
of SR data events, taken as background. Because the test takes the normalization from the data,
which presumably include the signal, $\hat{b}$ contains part of the signal, and the excess is
$n-\hat{b}=\mu(s_\epsilon-\epsilon S)$: a fraction $\epsilon$ of the signal is counted as
background, and a signal whose scores resemble those of the background
($s_\epsilon\approx\epsilon S$) produces no excess, however large $\mu$ is. The signal strength
$\mu_{5\sigma}$ is the smallest $\mu$ for which the most sensitive working point reaches
$Z_{\mathrm{loc}}=5$, with the uncertainties of Sect.~\ref{sec:stats}. A model with
$\mu_{5\sigma}<1$ would produce a local $5\sigma$ excess at its predicted cross section.

\paragraph{Injection} CWoLa must be retrained on the data in which a signal is sought. For
three benchmarks, $(m_\Phi,\rinv)=(2~\mathrm{TeV},0.4)$, $(3~\mathrm{TeV},0.2)$ and
$(4~\mathrm{TeV},0.6)$, signal events are drawn from the selected signal sample with
probabilities proportional to their weights and added to the SR$_g$ data, in numbers
$n_{\mathrm{inj}}=k\sqrt{N_{\mathrm{data}}}$ with $k\in\{0,0.5,1,2,3,5\}$; $k$ is the injected
$S/\sqrt{B}$. For each injection, the CWoLa classifiers are retrained against the template, all
events receive out-of-fold scores, and the test of Sect.~\ref{sec:stats} is performed for
CWoLa, AE and WNAE. The template is \textsc{Reweight}, the only one that passes the validation
in the pseudo-SR (Sect.~\ref{sec:res-pseudo}). Each injection is repeated 10 times with
independent signal draws and classifier seeds. Each repetition uses one assignment of the
events to folds, not the average over 10 assignments of the background-only tests
(Sect.~\ref{sec:cwola}); without signal, the spread over the repetitions is that of a single
assignment. Two figures of merit are reported: the largest local significance of the actual
test, including all uncertainties, and the figure of merit of Ref.~\cite{Bai:2023yhw}, the
maximum over the working points of $\mathrm{SIC}=\epsilon_S/\sqrt{\epsilon_B}$ times the
injected $S/\sqrt{B}$, which uses the true labels of the injected events and no background
uncertainty.

\subsection{Upper limits}
\label{sec:lim-method}

The AE and WNAE scores do not depend on the SR data, so every working point of the
background-only test is a counting experiment for every signal model, with the observed count
$n$ and the expected background $b\pm\sigma_b$ of that test (Sect.~\ref{sec:stats}). For a
signal of strength $\mu$, the count is modelled as
\begin{equation}
n \sim \mathrm{Pois}\left(b' + \mu\,(s_\epsilon-\epsilon S)\right),
\label{eq:count}
\end{equation}
where $b'$ follows a Gaussian of mean $b$ and width $\sigma_b$, with negative values set to
zero, and the other symbols are those of Eq.~(\ref{eq:fixedscore}). The term $-\mu\epsilon S$
is the part of the signal that the data-driven normalization counts as background, so working
points with $s_\epsilon\leq\epsilon S$ have no sensitivity. Upper limits $\mu_{\mathrm{up}}$ at
95\% confidence level (CL) are set with the CL$_s$ method~\cite{Junk:1999kv,Read:2002hq}, with
$n$ as test statistic. For each model, detector and template, the working point with the
smallest median expected limit is chosen before the observed count is considered, so that the
choice cannot favour a downward fluctuation of the data. A model is excluded when
$\mu_{\mathrm{up}}<1$, that is, when its predicted cross section is above the limit.

CWoLa is used with the classifiers of its background-only test, kept fixed. In that test each
data event is scored only by classifiers that were not trained on it (Sect.~\ref{sec:cwola}). A
signal event has not been seen by any classifier; to score it in the same way, it is placed at
random in one fold of each of the 10 fold assignments, scored by the mean of that fold's 20
classifiers, and its scores are averaged over the assignments. The working points and observed
counts are those of the background-only test, and the limits follow from Eq.~(\ref{eq:count}).
They are conservative: the classifiers learned only the difference between the data and the
template, whereas a CWoLa search with the signal in the data would also learn the signal. The
sensitivity of such a search is measured by injection (Sect.~\ref{sec:inj}).

\section{Results}
\label{sec:results}

\subsection{Closure in the control region}
\label{sec:res-closure}

\begin{figure}
\centering
\includegraphics[width=0.49\columnwidth]{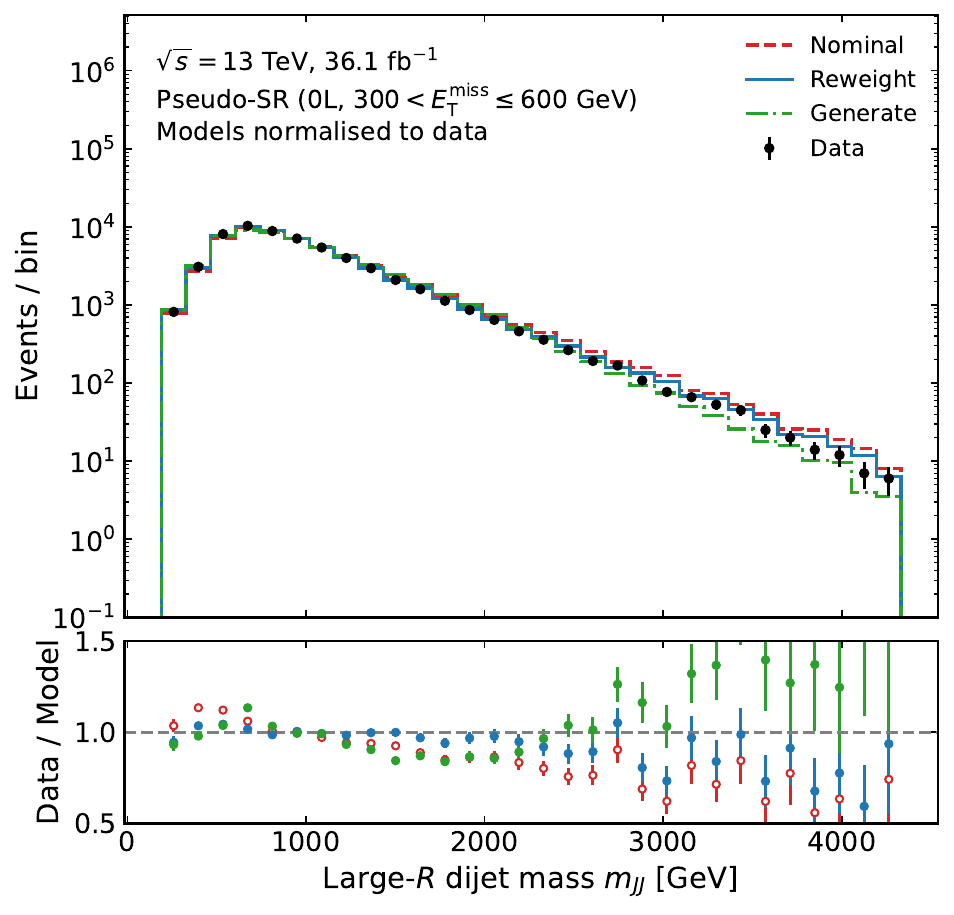}
\includegraphics[width=0.49\columnwidth]{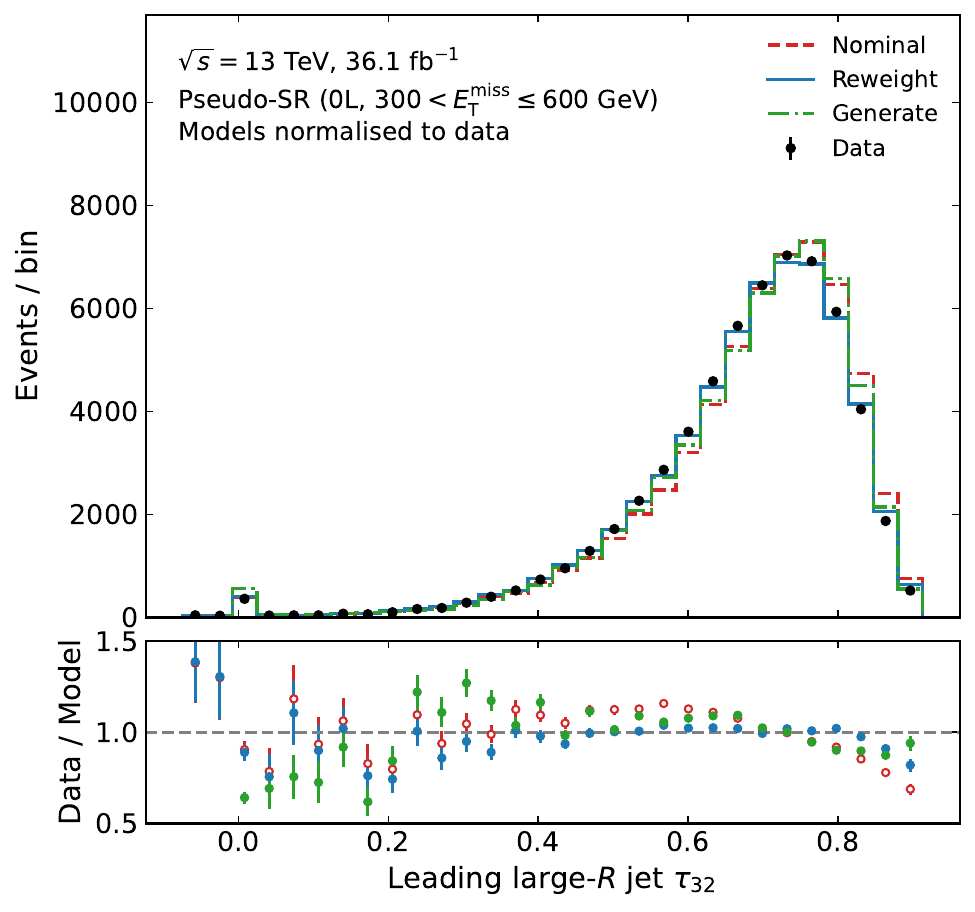}
\caption{Pseudo-SR data compared with the three templates, normalized to the data, for $\mjj$
(left) and $\tau_{32}^{j_1}$ (right). The lower panels show the ratio of data to each template}
\label{fig:dist}
\end{figure}

Table~\ref{tab:closure} summarizes the closure tests. All numbers in this subsection are
measured in the held-out CR$_g$ test set of each geometry (Sect.~\ref{sec:geometry}). In the
nominal geometry, the CWoLa classifier separates the data from the simulation with an AUC of
0.536, far above the value of 0.501 expected for a perfect template; \textsc{Reweight} reduces
it to 0.499 and \textsc{Generate} to 0.497. In the pseudo-SR geometry, the AUC drops from 0.535
for the simulation to 0.512 for \textsc{Reweight} and 0.507 for \textsc{Generate}, against
0.501 for a perfect template. The training region is dominated by multijet production, whose
simulation overestimates the tail of the $\mjj$ distribution; the same mismodelling is visible
in the pseudo-SR (Fig.~\ref{fig:dist}). The non-closure uncertainty, Eq.~(\ref{eq:snc}), drops
from 7.2\% for the simulation to 0.3\% for \textsc{Reweight} in the nominal geometry, and from
7.0\% to 2.3\% in the pseudo-SR geometry. The mean Wasserstein distance between data and
template drops from 0.0308 for the simulation to 0.0104 for \textsc{Reweight} and 0.0081 for
\textsc{Generate} in the nominal geometry, and from 0.0302 to 0.0160 and 0.0130 in the
pseudo-SR geometry. Inside the range of the context on which they were trained, both learned
backgrounds are therefore better than the simulation and close to a perfect template.

\begin{table*}
\caption{Closure and extrapolation of the background models. AUC of the CWoLa classifier for
data against each template in the held-out CR$_g$ test set and in SR$_g$ (median and 16th--84th
percentiles over the classifier runs), mean Wasserstein-1 distance over the scaled features,
and ratio of observed to predicted SR$_g$ yields. The last row of each block is the AUC
expected for a perfect template at the same sample size}
\label{tab:closure}
\begin{tabular*}{\textwidth}{@{\extracolsep{\fill}}llccccc@{}}
\hline\noalign{\smallskip}
Geometry & Background model & AUC (CR$_g$ test) & AUC (SR$_g$) & $\overline{W_1}$ (CR$_g$ test) & $\overline{W_1}$ (SR$_g$) & Obs./Pred. \\
\noalign{\smallskip}\hline\noalign{\smallskip}
Pseudo-SR & Simulation & $0.535^{+0.006}_{-0.002}$ & $0.543^{+0.001}_{-0.001}$ & 0.0302 & 0.0302 & 0.978 \\[2pt]
 & \textsc{Reweight} & $0.512^{+0.001}_{-0.006}$ & $0.511^{+0.000}_{-0.003}$ & 0.0160 & 0.0098 & 0.951 \\[2pt]
 & \textsc{Generate} & $0.507^{+0.007}_{-0.001}$ & $0.558^{+0.000}_{-0.002}$ & 0.0130 & 0.0450 & 0.901 \\[2pt]
 & Perfect template & 0.501 & 0.503 & & & 1 \\
\noalign{\smallskip}\hline\noalign{\smallskip}
Nominal & Simulation & $0.536^{+0.006}_{-0.000}$ & $0.525^{+0.012}_{-0.002}$ & 0.0308 & 0.0326 & 1.150 \\[2pt]
 & \textsc{Reweight} & $0.499^{+0.003}_{-0.013}$ & $0.522^{+0.003}_{-0.011}$ & 0.0104 & 0.0303 & 1.144 \\[2pt]
 & \textsc{Generate} & $0.497^{+0.007}_{-0.004}$ & $0.552^{+0.003}_{-0.006}$ & 0.0081 & 0.0579 & 1.038 \\[2pt]
 & Perfect template & 0.501 & 0.500 & & & 1 \\
\noalign{\smallskip}\hline
\end{tabular*}

\end{table*}

\subsection{Validation in the pseudo-SR}
\label{sec:res-pseudo}

In the pseudo-SR the data are background (Sect.~\ref{sec:geometry}), so a correct template must
be indistinguishable from them, and the full chain, from the extrapolation to the statistical
test, can be validated on real data.

\paragraph{Yields} The nominal simulation, normalized in CR$_g$, predicts 60,156 events for the
58,850 observed (ratio 0.978). \textsc{Reweight} and \textsc{Generate} predict 61,912 and
65,316 events (ratios 0.951 and 0.901). The simulation, normalized in CR$_g$, already describes
the yield within a few per cent, and the learned extrapolation does not improve it. The
statistical test takes the normalization from the data and is not affected.

\paragraph{Shapes} All numbers in this paragraph are measured in the pseudo-SR (SR$_g$ columns
of Table~\ref{tab:closure}). The CWoLa AUC between the data and the template is 0.543 for the
simulation, 0.511 for \textsc{Reweight} and 0.558 for \textsc{Generate}, against 0.503 for a
perfect template. The mean Wasserstein distance between data and template is 0.0302 for the
simulation, 0.0098 for \textsc{Reweight} and 0.0450 for \textsc{Generate}. The AUC of
\textsc{Reweight} is therefore close to that of a perfect template, and Fig.~\ref{fig:dist}
shows that it removes most of the excess of the simulation in the $\mjj$ tail.
\textsc{Generate} fails, although it closes in CR$_g$: its AUC and its $W_1$ are larger than
those of the simulation. The failure is in the $\tau$ ratios. For \textsc{Generate}, their mean
$W_1$ is 0.014 in the CR$_g$ test set but 0.053 in the pseudo-SR, compared with 0.011 for
\textsc{Reweight} in the pseudo-SR, and the five flows of the ensemble, trained alike, disagree
there: their individual $W_1$ values for the $\tau$ ratios range from 0.016 to 0.127. The flow
learns $p_{\mathrm{data}}(x|m)$ inside the training range of $m$, but its extrapolation to
larger $\met$ is not constrained by the data, whereas the likelihood ratio learned by
\textsc{Reweight}, close to one and multiplying a simulation that carries the $\met$ dependence
of the features, extrapolates well.

\begin{figure*}
\centering
\includegraphics[width=\textwidth]{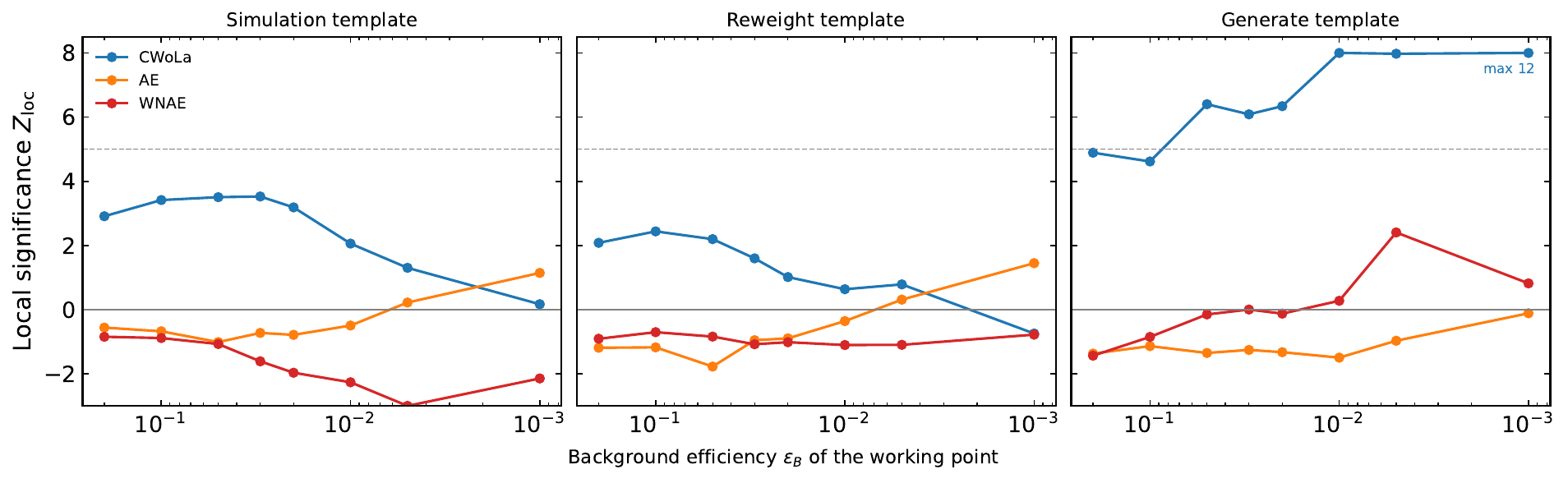}
\caption{Background-only test in the pseudo-SR: local significance at each working point for
CWoLa, the AE and the WNAE, with the simulation (left), \textsc{Reweight} (middle) and
\textsc{Generate} (right) as template. Values above 8 are drawn at 8, values below $-3$ at $-3$}
\label{fig:zloc-ps}
\end{figure*}

\paragraph{Background-only test} Figure~\ref{fig:zloc-ps} and Table~\ref{tab:null} give the
result of the test for the three anomaly detectors. With the \textsc{Reweight} template, CWoLa
finds a largest local significance of $2.45\,\sigma$ and a global significance of
$2.03\,\sigma$, compatible with the background-only hypothesis. With the simulation, the
non-closure uncertainty of 7.0\%, added because the simulation does not close in CR$_g$, does
not cover its mismodelling in the pseudo-SR: at $\epsilon=3\%$ the data exceed the expectation
by 28\%, and the classifier finds $Z_{\mathrm{loc}}=3.54$ ($Z_{\mathrm{glob}}=3.24$). With
\textsc{Generate} it reports a false discovery: the data exceed the expectation by a factor of
up to 5.87 at the tightest working point, and $Z_{\mathrm{loc}}=12.37$; the non-closure
measured in CR$_g$ (1.4\%) does not cover the failure of the extrapolation. With
\textsc{Reweight} and with the simulation, the AE and WNAE find no excess: their global
significances are at most $0.89\,\sigma$, and their score distributions agree with the
\textsc{Reweight} template (AUC of the score between data and template 0.497 for both). With
\textsc{Generate}, the WNAE finds $Z_{\mathrm{loc}}=2.40$ at $\epsilon=0.5\%$
($Z_{\mathrm{glob}}=2.10$): the template contains too few events at high WNAE score. This is
the failure of the extrapolation that CWoLa finds, at a much lower significance.

\subsection{Signal region}
\label{sec:res-sr}

The SR contains 2,482 data events. Its background is dominated by $Z(\to\nu\nu)$+jets and
$W$+jets, while multijet production makes up 22\% of the simulation, compared with 67\% in
CR0L.

\paragraph{Yields} The simulation, normalized with the leptonic-CR factors and
$k_{\mathrm{CR}}$, predicts 2,159 events (observed/predicted 1.150). \textsc{Reweight} predicts
2,171 (1.144): its weights change the SR yield of the simulation by only about 0.5\%, and the
members of the ensemble agree on this within 3.6\%. The deficit comes from the normalization.
In CR0L, where multijet production makes up 67\% of the simulation, the ratio of data to
simulation is $k_{\mathrm{CR}}=0.760$. This factor is applied in the SR to $Z$+jets and
$W$+jets events whose normalization the leptonic CRs had already fixed, while the ratio there
is 0.88 (Sect.~\ref{sec:norm}). Within the held-out test set of CR0L the ratio of data to
normalized simulation changes little with $\met$, from 1.01 at $250<\met\leq275$~GeV to 1.06 at
$450<\met\leq600$~GeV, so \textsc{Reweight}, conditioned on $\met$, has no trend to extrapolate
and leaves the normalization almost unchanged. In the pseudo-SR, whose composition is close to
that of its CR, the normalization holds. \textsc{Generate} predicts 2,391 events (1.038). The
test of the background-only hypothesis takes the normalization from the data and is not
affected.

\paragraph{Shapes} All numbers in this paragraph are measured in the SR (SR$_g$ columns of the
nominal geometry in Table~\ref{tab:closure}). The CWoLa AUC between the data and the template
is 0.525 for the simulation, 0.522 for \textsc{Reweight} and 0.552 for \textsc{Generate},
against 0.500 for a perfect template at the sample size of the SR. The mean Wasserstein
distance between data and template is 0.0326 for the simulation, 0.0303 for \textsc{Reweight}
and 0.0579 for \textsc{Generate}. \textsc{Reweight} again describes the feature distributions
best, but in the SR it improves only slightly on the simulation.

\begin{figure*}
\centering
\includegraphics[width=\textwidth]{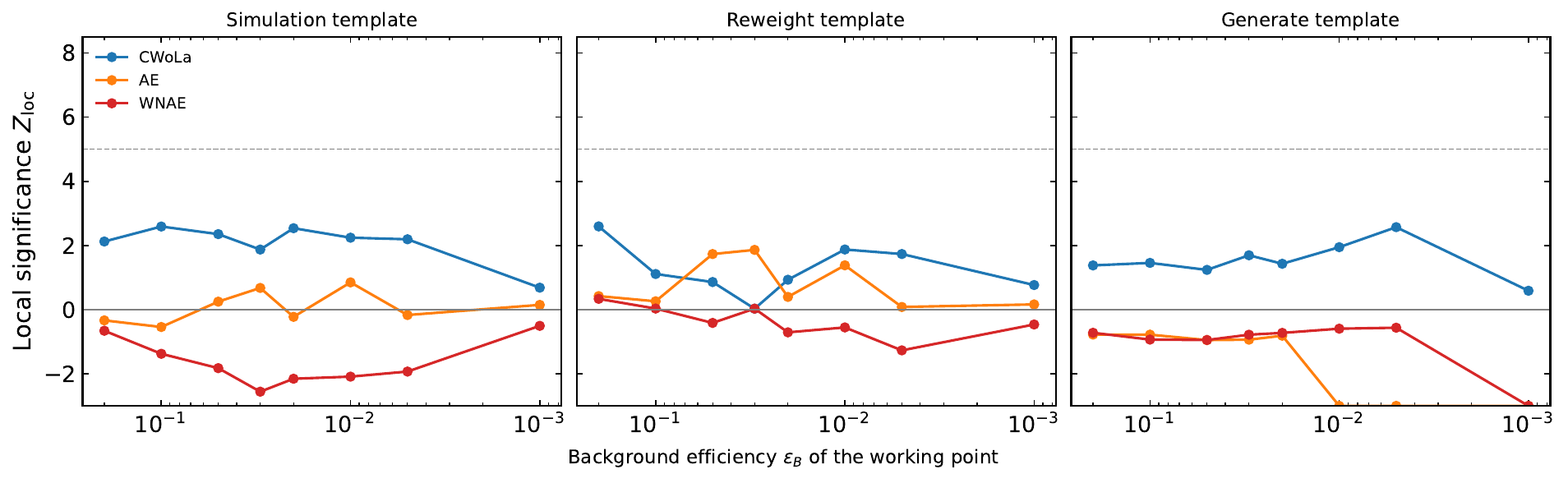}
\caption{Background-only test in the SR: local significance at each working point for CWoLa,
the AE and the WNAE, with the simulation (left), \textsc{Reweight} (middle) and
\textsc{Generate} (right) as template. Working points that select no data event are drawn at
$-3$}
\label{fig:zloc-sr}
\end{figure*}

\paragraph{Background-only test} With the \textsc{Reweight} template, CWoLa finds a largest
local significance of $2.59\,\sigma$ and a global significance of $2.00\,\sigma$
(Fig.~\ref{fig:zloc-sr}), compatible with the background-only hypothesis. The scores are
averaged over 10 assignments of the events to folds; independent averages give
$Z_{\mathrm{glob}}$ between 1.54 and 2.26, and single assignments between 0.56 and 2.93
(Sect.~\ref{sec:disc-ad}). With the simulation ($Z_{\mathrm{loc}}=2.59$,
$Z_{\mathrm{glob}}=2.03$) and with \textsc{Generate} ($Z_{\mathrm{loc}}=2.57$,
$Z_{\mathrm{glob}}=2.19$), the classifier finds the same template mismodelling as in the
pseudo-SR, with lower significance because the SR contains 24 times fewer events. Since
\textsc{Generate} failed the validation in the pseudo-SR, its excess in the SR is not evidence
for a signal. The AE and WNAE find largest local significances of 1.86 and $0.34\,\sigma$ with
\textsc{Reweight} (global 1.16 and $-0.60\,\sigma$) and at most $0.85\,\sigma$ with the other
templates. The largest deviation of each detector with the validated template is described in
Sect.~\ref{sec:res-excess}.

\begin{table}
\caption{Test of the background-only hypothesis: largest local significance over the working
points and global significance, for each anomaly detector and template}
\label{tab:null}
\begin{tabular*}{\columnwidth}{@{\extracolsep{\fill}}lcccccc@{}}
\hline\noalign{\smallskip}
 & \multicolumn{2}{c}{CWoLa} & \multicolumn{2}{c}{AE} & \multicolumn{2}{c}{WNAE} \\
Template & $Z_{\mathrm{loc}}$ & $Z_{\mathrm{glob}}$ & $Z_{\mathrm{loc}}$ & $Z_{\mathrm{glob}}$ & $Z_{\mathrm{loc}}$ & $Z_{\mathrm{glob}}$ \\
\noalign{\smallskip}\hline\noalign{\smallskip}
\multicolumn{7}{@{}l}{Pseudo-SR} \\
Simulation & 3.54 & 3.24 & 1.14 & 0.69 & $-0.85$ & $-1.47$ \\
\textsc{Reweight} & 2.45 & 2.03 & 1.45 & 0.89 & $-0.70$ & $-1.42$ \\
\textsc{Generate} & 12.37 & $>4.4$ & $-0.11$ & $-0.45$ & 2.40 & 2.10 \\
\noalign{\smallskip}\hline\noalign{\smallskip}
\multicolumn{7}{@{}l}{SR} \\
Simulation & 2.59 & 2.03 & 0.85 & 0.11 & $-0.51$ & $-1.43$ \\
\textsc{Reweight} & 2.59 & 2.00 & 1.86 & 1.16 & 0.34 & $-0.60$ \\
\textsc{Generate} & 2.57 & 2.19 & $-0.78$ & $-0.82$ & $-0.56$ & $-0.83$ \\
\noalign{\smallskip}\hline
\end{tabular*}

\end{table}

\subsection{Deviations in the SR}
\label{sec:res-excess}

Table~\ref{tab:dev} gives, for each anomaly detector with the \textsc{Reweight} template, the
working point of its largest local deviation and the $\met$ distribution of the selected
events. The \emph{category} contains the events in which the second large-$R$ jet has at most
two constituents, so that its $\tau_{21}$ or $\tau_{32}$ takes the fallback value of
Sect.~\ref{sec:objects}.

\begin{table*}
\caption{Largest local deviation of each anomaly detector in the SR with the \textsc{Reweight}
template: working point $\epsilon$, observed ($n$) and expected ($b$) data events above the
threshold, local significance, events in the $\tau$-fallback category, and observed and
expected events in bins of $\met$ (in GeV) among the selected events. The template is
normalized as in the test, to $b=\epsilon N_{\mathrm{data}}$ above the threshold, and in the
first row to all SR data. The uncertainty of $b$ is that of the test; those of the $\met$ bins
are statistical and from the ensemble only}
\label{tab:dev}
\footnotesize
\setlength{\tabcolsep}{3pt}
\begin{tabular*}{\textwidth}{@{\extracolsep{\fill}}lccccccccc@{}}
\hline\noalign{\smallskip}
 & $\epsilon$ (\%) & $n$ & $b$ & $Z_{\mathrm{loc}}$ & Category & \multicolumn{4}{c}{$n$ / $b$ in bins of $\met$} \\
 & & & & & $n$ / $b$ & 600--700 & 700--850 & 850--1100 & $>1100$ \\
\noalign{\smallskip}\hline\noalign{\smallskip}
SR & -- & 2,482 & -- & -- & 51 / 37.2 & 1445 / $1434.2\pm22.4$ & 679 / $722.3\pm13.1$ & 300 / $268.8\pm8.9$ & 58 / $56.7\pm4.5$ \\
CWoLa & 20 & 563 & $496.3\pm11.3$ & 2.59 & 39 / 24.7 & 345 / 295.2 & 143 / 145.2 & 67 / 47.0 & 8 / 8.9 \\
AE & 3 & 93 & $74.4\pm3.8$ & 1.86 & 13 / 5.5 & 30 / 26.5 & 19 / 19.2 & 25 / 15.0 & 19 / 13.7 \\
WNAE & 20 & 505 & $496.3\pm11.0$ & 0.34 & 51 / 37.2 & 249 / 243.3 & 137 / 145.6 & 81 / 75.6 & 38 / 31.8 \\
\noalign{\smallskip}\hline
\end{tabular*}

\end{table*}

\paragraph{CWoLa} The largest deviation is at the loosest working point, $\epsilon=20\%$
($Z_{\mathrm{loc}}=2.59$). The selected data exceed the template in the category and at
$600<\met<700$~GeV and $850<\met<1100$~GeV; their medians of $\met$, $\HT$ and $\mjj$, 672,
1146 and 956~GeV, are close to those of the template, 677, 1137 and 923~GeV. The tighter
working points select mostly category events: at $\epsilon=0.5\%$, 20 data events are selected
for $12.4\pm1.6$ expected, 19 of them in the category (8.6 expected), and at $\epsilon=0.1\%$,
4 of the 4.

\paragraph{AE} The largest deviation is at $\epsilon=3\%$ ($Z_{\mathrm{loc}}=1.86$), with 13
events in the category for 5.5 expected. The selected data exceed the template mostly at
$\met>850$~GeV, and have larger medians of $\met$, $\HT$ and $\mjj$ than the template: 832,
1611 and 1158~GeV, compared with 782, 1505 and 1092~GeV.

\paragraph{WNAE} No working point deviates; the largest local significance, 0.34, is at
$\epsilon=20\%$. The medians of $\HT$ and $\mjj$ of the selected events are 1349 and 1103~GeV
in the data and 1393 and 1185~GeV in the template. 

\begin{figure*}
\centering
\includegraphics[width=0.49\textwidth]{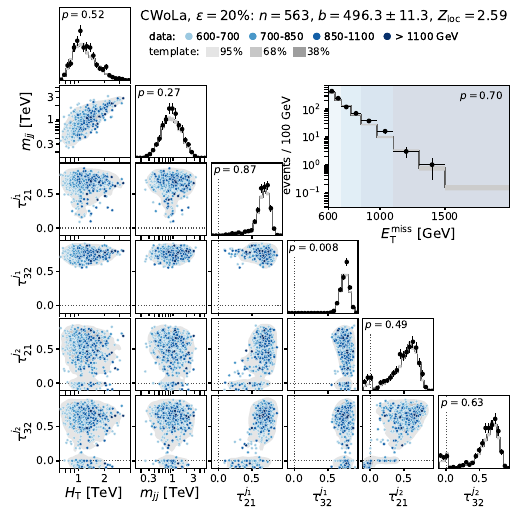}\hfill
\includegraphics[width=0.49\textwidth]{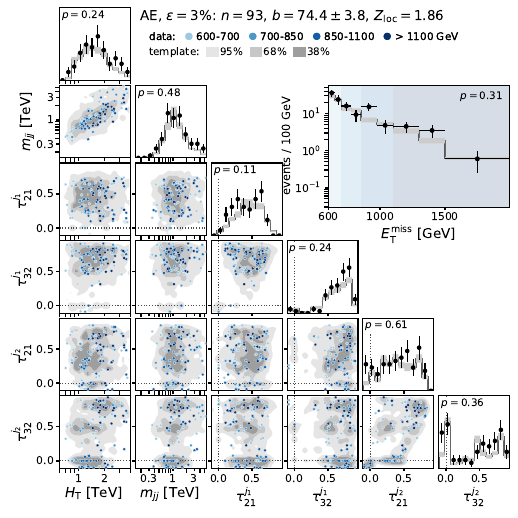}\\[4pt]
\includegraphics[width=0.49\textwidth]{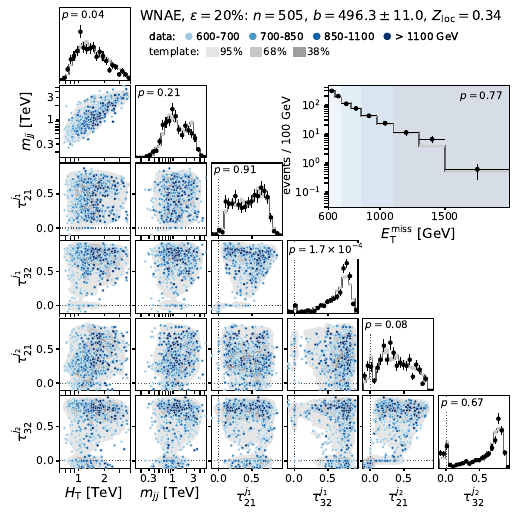}\hfill
\begin{minipage}[b]{0.47\textwidth}
\caption{Events in the SR above the threshold of the largest local deviation of CWoLa (top
left), the AE (top right) and the WNAE (bottom left) with the \textsc{Reweight} template
(Table~\ref{tab:dev}). Data (points, coloured by $\met$) and template (shaded regions that
contain 38, 68 and 95\% of its weight) are shown for every pair of $\HT$, $\mjj$ and the $\tau$
ratios of the two large-$R$ jets. Diagonal: selected data (points) and template (line, with its
statistical uncertainty, normalized to $b$), with the $p$-value of a weighted
Kolmogorov--Smirnov test of the shapes. Upper right of each panel: the $\met$ distribution,
with the bins of the colour scale. Events left of or below the dotted lines carry the fallback
$\tau$ values}
\label{fig:devpairs}
\vspace{1.5cm}
\end{minipage}
\end{figure*}

Figure~\ref{fig:devpairs} shows the events selected by each detector in every pair of $\HT$,
$\mjj$ and the $\tau$ ratios, with the data coloured by $\met$.

In the events selected by the WNAE, $\tau_{32}^{j_1}$ is larger in the data than in the template ($p = 1.7 \times 10^{-4}$, Fig.~\ref{fig:devpairs}). This is not specific to the WNAE: the same difference is present in the whole SR ($p = 0.003$) and in the events selected by the AE at $\varepsilon = 20\%$ ($p = 0.001$). It shows that the template does not describe $\tau_{32}^{j_1}$ perfectly in the SR. For the AE, Fig.~\ref{fig:devpairs} shows only the 93 events selected at $\varepsilon = 3\%$, too few to resolve a difference of this size.

\subsection{Sensitivity to the semi-visible-jet grid}
\label{sec:res-grid}

\begin{figure*}
\centering
\includegraphics[width=\textwidth]{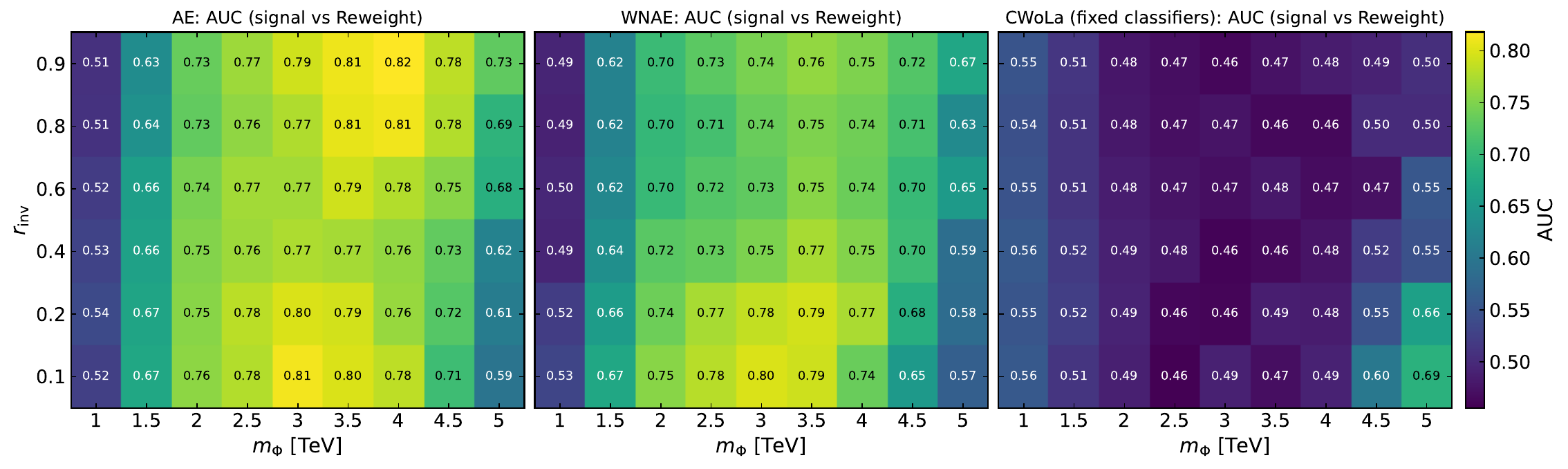}
\caption{AUC of the AE (left) and WNAE (middle) scores and of the fixed CWoLa classifiers
(right) between each $t$-channel SVJ model and the \textsc{Reweight} template in the SR, on one
colour scale}
\label{fig:grid}
\end{figure*}

Figure~\ref{fig:grid} shows the AUC between each signal model and the \textsc{Reweight}
template for the AE and WNAE scores and the fixed CWoLa classifiers in the SR. The
contamination ratio of CR0L is between 0.005 and 0.080 for all models, so the assumption of a
signal-free training region holds for the whole grid.

The separation depends mostly on the mediator mass: at $m_\Phi=1$~TeV the AUC is about 0.5, and
between 2 and 4.5~TeV it is 0.71--0.82 for the AE and 0.65--0.80 for the WNAE. In the SR, the
plain AE separates signal from background better than the WNAE for 50 of the 54 models, with
AUCs up to 0.82 against 0.80 and a largest SIC of 2.5 against 1.9. In the pseudo-SR, where the
signals are softer, the AE is better for 51 models, while the WNAE reaches the larger SIC (1.9
against 1.3). The WNAE score is the average of 5 trainings. A single training is better than
the AE for between 0 and 23 of the 54 models in the SR, depending on its seed, and the AUC of
one model differs between the trainings by up to 0.29 (median 0.20). The AE is trained once, so
its own dependence on the seed is not measured. Both autoencoders reach only moderate SIC
values: the features available to them, five variables of two large-$R$ jets, carry limited
information about a semi-visible jet, and the smeared signal shares the substructure response
of SM jets.

The fixed CWoLa classifiers have learned the difference between the data and the template, not
the signal, and separate the signal little: their AUC is between 0.46 and 0.69, and at most
0.56 up to $m_\Phi=4$~TeV; the largest value is for $m_\Phi=5$~TeV and $\rinv=0.1$.

At the predicted cross sections, the AE would produce a $5\sigma$ excess ($\mu_{5\sigma}<1$)
for 12 models and the WNAE for 10, all with $m_\Phi\leq2$~TeV. These models add hundreds to
thousands of events to the 2,482 of the SR, and the ATLAS search~\cite{ATLAS:2023swa} excludes
all of them. The anomaly-detection test is less sensitive than a dedicated search because it
takes the normalization from the data and tests only the shape of the score distribution. For
$m_\Phi=1$~TeV, whose signals resemble the background in the features, the WNAE reaches
$5\sigma$ at no signal strength and the AE only for $\rinv\leq0.4$: most of the signal is
absorbed by the normalization.

\subsection{Signal injection}
\label{sec:res-inj}

\begin{figure*}
\centering
\includegraphics[width=0.9\textwidth]{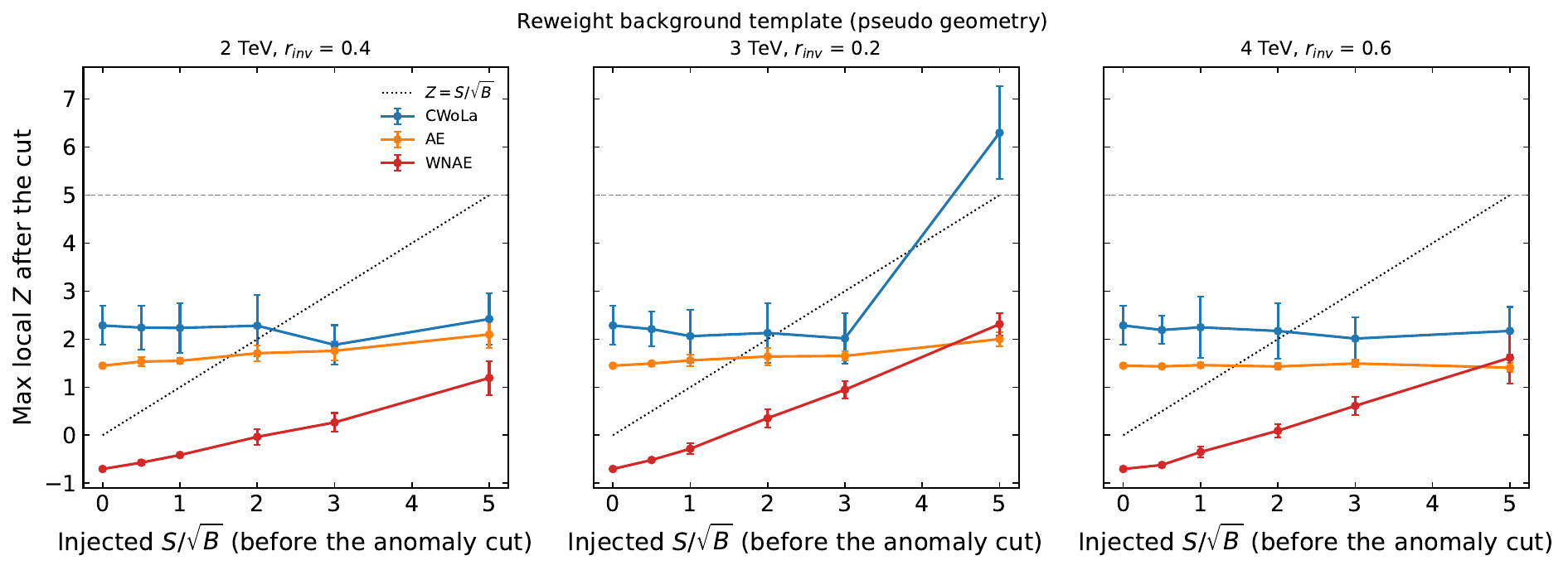}\\
\includegraphics[width=0.9\textwidth]{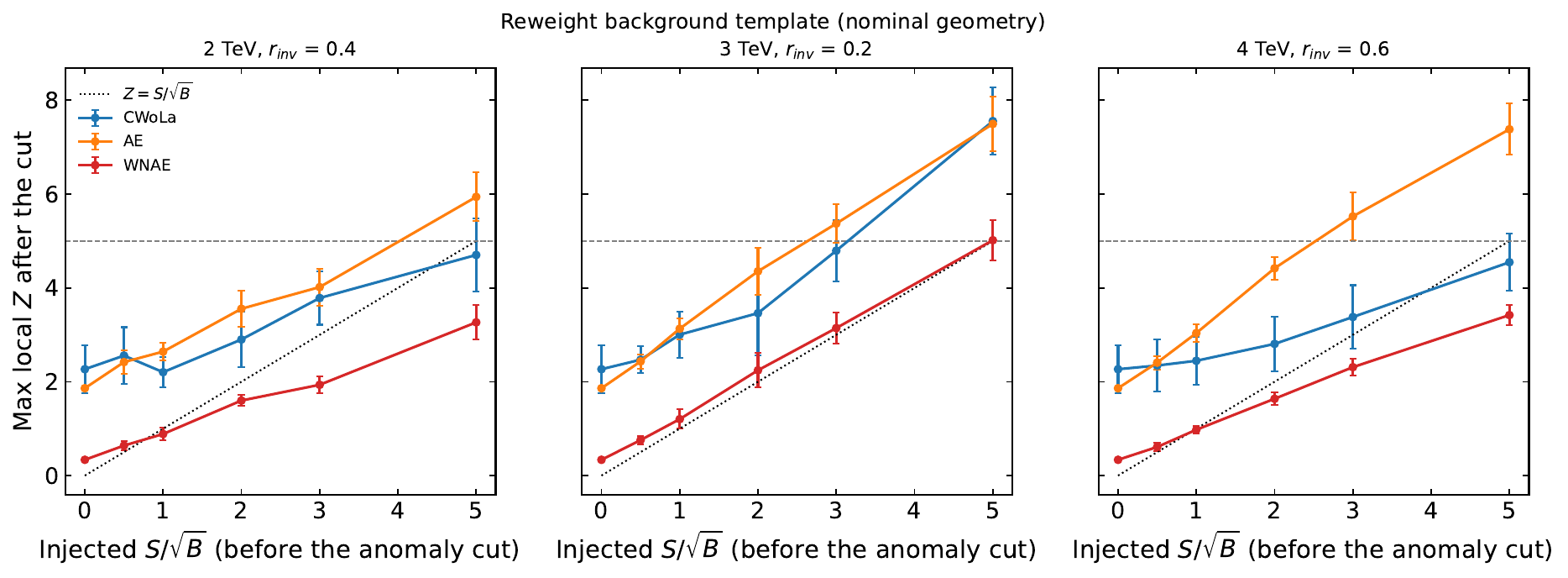}
\caption{Signal injection with the \textsc{Reweight} template in the pseudo-SR (top) and the SR
(bottom): largest local significance of the background-only test against the injected
$S/\sqrt{B}$, for the three benchmarks (columns) and the three anomaly detectors. The points
are the mean and the error bars the standard deviation over the repetitions. The dashed line
marks $5\sigma$, the dotted line $Z=S/\sqrt{B}$}
\label{fig:inj}
\end{figure*}

Figure~\ref{fig:inj} shows the largest local significance of the background-only test as a
function of the injected $k=S/\sqrt{B}$, with the \textsc{Reweight} template. The dotted line,
$Z=k$, is what a test without background uncertainty would find if it kept every signal event
and no background. An anomaly detector is useful where its curve rises above this line.

\paragraph{Pseudo-SR} Only the retrained CWoLa classifier reaches $5\sigma$ for $k\leq5$, at
$k=4.4$ for the 3~TeV benchmark; for the 2 and 4~TeV benchmarks it reaches 2.4 and
$2.2\,\sigma$ at $k=5$. Without signal it finds $2.3\,\sigma$, averaged over the repetitions,
which then differ only in the classifier seeds and the assignment of events to folds. The AE
and WNAE, whose scores are fixed, start at 1.4 and $-0.7\,\sigma$. At $k=5$ the WNAE finds at
most $2.3\,\sigma$ (3~TeV) and the AE $2.1\,\sigma$ (2~TeV). For the 2 and 4~TeV benchmarks,
CWoLa gains less from the injected signal than the WNAE, and its higher significance comes from
its starting value; for the 3~TeV benchmark it gains more, and rises to $6.3\,\sigma$ at $k=5$.

\paragraph{Signal region} The SR contains 24 times fewer events, so the same $k$ corresponds to
fewer signal events: 249 at $k=5$, against 1,213 in the pseudo-SR. Here the AE is the most
sensitive detector. It reaches $5\sigma$ at $k=4.02$, 2.64 and 2.53 for the 2, 3 and 4~TeV
benchmarks. Without signal it finds $1.9\,\sigma$, the deviation at high $\met$ of the
background-only test, and it gains more from the signal than the other two detectors: for the
3~TeV benchmark it rises to $7.5\,\sigma$ at $k=5$. The WNAE starts at $0.3\,\sigma$ and rises
to $5.0\,\sigma$ for this benchmark, which it reaches at $k=4.98$, and to 3.3 and
$3.4\,\sigma$ at $k=5$ for the 2 and 4~TeV benchmarks. CWoLa passes the background-only test in
the SR with \textsc{Reweight} (Sect.~\ref{sec:res-sr}) and starts from $2.3\,\sigma$. It
reaches $5\sigma$ at $k=3.15$ for the 3~TeV benchmark, after the AE and before the WNAE, and
4.7 and $4.5\,\sigma$ at $k=5$ for the others.

\begin{figure*}
\centering
\includegraphics[width=0.85\textwidth]{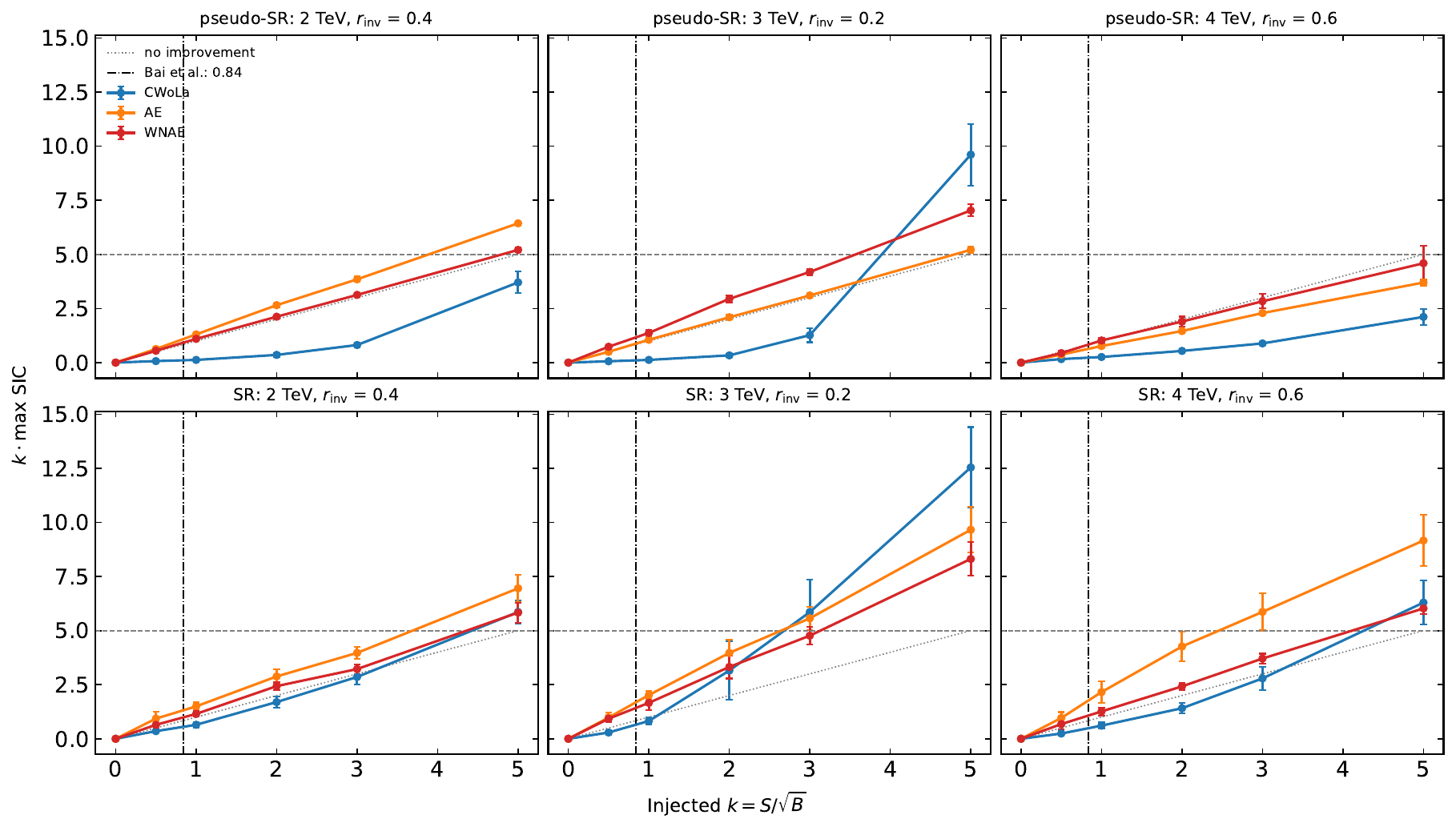}
\caption{Figure of merit of Ref.~\cite{Bai:2023yhw}, $k\cdot\max\mathrm{SIC}$, against the
injected $k=S/\sqrt{B}$ with the \textsc{Reweight} template, in the pseudo-SR (top) and the SR
(bottom), for the three benchmarks (columns). The horizontal line marks the value 5, the dotted
diagonal no improvement ($\max\mathrm{SIC}=1$), and the vertical line the injection $k=0.84$ at
which Ref.~\cite{Bai:2023yhw} reached 5}
\label{fig:bai}
\end{figure*}

Figure~\ref{fig:bai}, similar to Ref.~\cite{Bai:2023yhw}, gives $k\cdot\max\mathrm{SIC}$,
computed with the true labels of the injected events. For CWoLa with \textsc{Reweight}, this
figure of merit reaches 5 in the pseudo-SR only for the 3~TeV benchmark, at $k=3.89$, and in
the SR at $k=4.43$, 2.68 and 4.26 for the 2, 3 and 4~TeV benchmarks.
Reference~\cite{Bai:2023yhw} found $k=0.84$. In the pseudo-SR, the AE reaches 5 at $k=3.89$ and
4.80 and the WNAE at $k=4.80$ and 3.57 for the 2 and 3~TeV benchmarks; for the 4~TeV benchmark
no detector reaches 5 up to $k=5$. In the SR the AE reaches 5 first, at $k=3.69$, 2.64 and
2.46, and the WNAE at $k=4.36$, 3.13 and 4.11. The maximum SIC of CWoLa grows with the injected
signal, from 0.12 at $k=1$ to 1.92 at $k=5$ for the 3~TeV benchmark in the pseudo-SR, as
expected for a classifier that learns the signal from the data. The maximum SIC of the AE and
WNAE does not depend on $k$ beyond statistical fluctuations. The figure of merit ignores the
uncertainty of the background and the trials factor, so it is generally reached at smaller $k$ than the $5\sigma$ of the actual test. The exception is the AE for the 3~TeV benchmark in the SR ($k = 2.64$ for both), where the test already starts at $1.9\sigma$ without signal.

\subsection{Upper limits}
\label{sec:res-lim}

\begin{figure*}
\centering
\includegraphics[width=\textwidth]{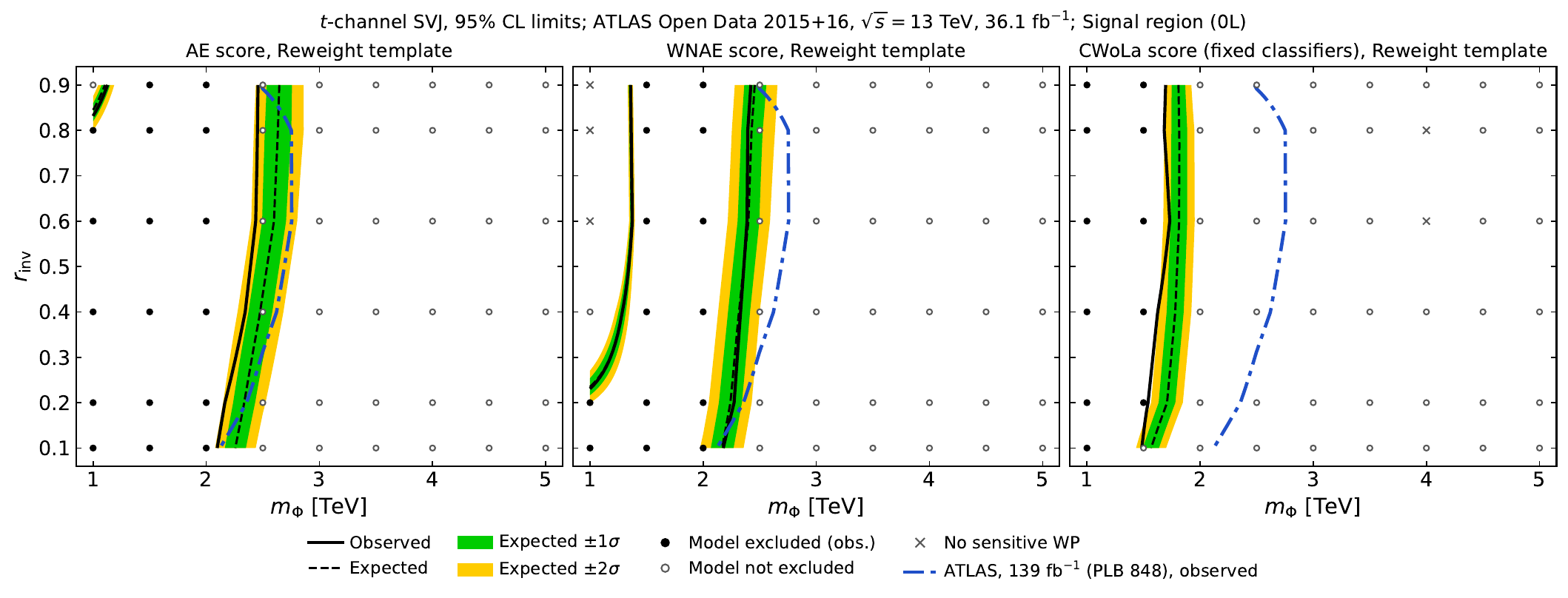}
\caption{Upper limits at 95\% CL in the $(m_\Phi,\rinv)$ plane of the $t$-channel SVJ models,
from the AE (left) and WNAE (middle) scores and the fixed CWoLa classifiers (right) with the
\textsc{Reweight} template in the SR. Observed (solid) and median expected (dashed) exclusion
contours, with the $\pm1\sigma$ and $\pm2\sigma$ bands of the expected limit. Filled markers
show excluded models, open markers models that are not excluded, and crosses models for which no
working point is sensitive. The blue dash-dotted line, the same in every panel, is the observed
exclusion of the ATLAS search~\cite{ATLAS:2023swa}, which used 139~fb$^{-1}$ of Run~2 data and
a binned likelihood fit of two kinematic observables in its SR and CRs, with systematic
uncertainties. It is drawn from the published cross-section limits for the same
models~\cite{hepdata.144506.v1}, with the same interpolation between the models as the other
contours}
\label{fig:excl}
\end{figure*}

Figure~\ref{fig:excl} shows the part of the $(m_\Phi,\rinv)$ plane that the counting test of
Sect.~\ref{sec:lim-method} excludes, with the AE and WNAE scores, the fixed CWoLa classifiers
and the \textsc{Reweight} template in the SR. With the AE, 17 of the 54 models are excluded (20
expected), up to $m_\Phi=2$~TeV. With the WNAE, 14 are excluded (14 expected), up to
$m_\Phi=2$~TeV. With CWoLa, 11 are excluded (12 expected), up to $m_\Phi=1.5$~TeV; its expected
limits are weaker than those of the better autoencoder by a median factor of 17.3. Of the 48
models above $m_\Phi=1$~TeV, the AE gives the best expected limit for 45 and the WNAE for 2.

The limits on the cross section are strongest at $m_\Phi=2$--2.5~TeV. At $m_\Phi=1$~TeV the
signal resembles the background in the features (Sect.~\ref{sec:res-grid}) and is largely
absorbed by the data-driven normalization: with the AE, 5 of the 6 models are excluded, and with the WNAE only the 2 with $r_\mathrm{inv} \le 0.2$, despite their large cross sections; for the 3 models with $r_\mathrm{inv} \ge 0.6$, no WNAE working point is sensitive. CWoLa
excludes all 6 of them. These models add 11,031 to 33,448 signal events to the 2,482 data
events of the SR, so that a small difference in shape suffices: at the working points that set
their limits, $\epsilon=10$ or 20\%, the CWoLa classifiers keep only 1.28 to 1.46 times as much
signal as background. These exclusions rest on the large yield of the signal rather than on a
feature that distinguishes it. For heavier mediators the fraction of the signal in the SR
falls, partly through the sanity cuts (Sect.~\ref{sec:geometry}), so the limit on the cross
section weakens while the predicted cross section falls.

The observed limits of the AE are weaker than expected, by a median factor of 1.78, because its
working points contain more data than expected: the high-$\met$ deviation of its background-only
test, with local deviations of up to $1.9\,\sigma$ at the chosen working points. The WNAE
limits agree with the expected ones (median ratio 1.02). The CWoLa limits are set at the
loosest working point, $\epsilon=20\%$, where its background-only test finds its largest
deviation (Sect.~\ref{sec:res-excess}), for 19 models, and at $\epsilon=10$, 5, 3 or 0.1\% for 33; for the remaining 2, with $m_\Phi = 4$~TeV and $r_\mathrm{inv} = 0.6$ and 0.8, no working point is sensitive. The observed CWoLa limits are weaker than expected by a median factor of 1.47. With the
simulation and with \textsc{Generate}, which failed the validation, no limits are quoted. These
limits illustrate the workflow. They include no systematic uncertainty of the simulation or of
the signal (Sect.~\ref{sec:conclusion}), and they test only the shape of the score
distribution. The ATLAS search~\cite{ATLAS:2023swa}, which also uses the yields, excludes 21 of
the 54 models, compared with 17 here with the AE. For 6 models with $m_\Phi=2$--5~TeV, however,
the observed cross-section limit of the WNAE is stronger than that of the ATLAS search.

\section{Discussion}
\label{sec:discussion}

\subsection{The method of Bai et al. in a real analysis}
\label{sec:disc-bai}

The two methods were developed on a simulated dataset in which ``data'' and ``simulation''
differ only in the scale choices and the tune of one process, QCD dijet
production~\cite{Bai:2023yhw}. Real data differ from the simulation in the process composition,
the normalization, the detector response and the tails, and the CR is defined by the event
selection of an existing search. Five findings summarize how the methods carry over.

\paragraph{\textsc{Reweight} extrapolates the shapes} In both geometries \textsc{Reweight}
closes in CR$_g$ (AUC 0.499 and 0.512, against 0.501 for a perfect template), describes the
pseudo-SR data almost as well as a perfect template (AUC 0.511 against 0.503), and passes the
background-only test in the pseudo-SR with all three anomaly detectors. The likelihood ratio
between data and simulation, learned at low $\met$, is a valid shape correction at high $\met$.
This is the central assumption of Ref.~\cite{Bai:2023yhw}, and it holds in the pseudo-SR of
real data. In the SR, the test with \textsc{Reweight} is compatible with the background-only
hypothesis for all three detectors: CWoLa gives $Z_{\mathrm{glob}}=2.00$ and the AE 1.16. The
tightest CWoLa working points select events of the $\tau$-fallback category, the AE deviation
is at high $\met$, and the whole SR contains more data than the template at
$850<\met\leq1100$~GeV (Sect.~\ref{sec:res-excess}).

\paragraph{The normalization does not extrapolate across processes} The normalization factor
$k_{\mathrm{CR}}=0.760$ is the ratio of data to simulation in CR0L, a property of the multijet
simulation that makes up 67\% of it there. Applied in the SR to $Z$+jets and $W$+jets events,
whose normalization the leptonic CRs had already fixed, it gives a prediction that the data
exceed by a factor of 1.150 (Sect.~\ref{sec:res-sr}). \textsc{Reweight} learns how the ratio of
data to simulation varies with $(x,m)$, with the two classes at equal total weight. In CR0L
this ratio changes little with $\met$, and the weights change the SR yield by only about 0.5\%,
so they do not correct the normalization. The study of Ref.~\cite{Bai:2023yhw} has a single
process and cannot show this effect. The method learns $p_{\mathrm{data}}/p_{\mathrm{sim}}$ as
a function of $(x,m)$ only, so it assumes that the process composition at a given $(x,m)$ is
the same in data and simulation, and that the per-process mismodelling extrapolates in the same
way. In a real analysis either the normalization is taken from data, as here, which costs the
sensitivity to signals that only add events, or the process composition must enter the
training, for example through per-process weights fixed in dedicated CRs or additional context
variables that separate the processes.

\paragraph{\textsc{Generate} does not extrapolate in real data} Tuned for closure, the flow
reaches AUCs of 0.497 and 0.507 in CR$_g$, close to \textsc{Reweight}, yet it fails in the
pseudo-SR, where CWoLa reports a false discovery with $Z_{\mathrm{loc}}=12.37$. In the SR, its
background-only test gives $Z_{\mathrm{glob}}=2.19$. Reference~\cite{Bai:2023yhw} also found
\textsc{Generate} to be less precise than \textsc{Reweight}, but usable. Its flows were trained
on 9.2 million events in its CR, 71 times more than the 129,547 data events of CR$_g$ here and
112 times more than the 82,467 of the pseudo-SR geometry, and it found that such large training
sets were necessary for \textsc{Generate}, whereas \textsc{Reweight} worked with smaller ones.
Here, the flows learn the conditional density of the features from these few events in a part of
the context plane that does not overlap with the SR, and nothing in the training constrains how
it changes beyond that part: flows that agree in CR$_g$ disagree in the pseudo-SR.
\textsc{Reweight} only needs to learn a ratio close to one, and the simulation provides the
$\met$ dependence of the features. The non-closure uncertainty $\sigma_{\mathrm{NC}}$ measured
in CR$_g$ does not cover the failure, since it is a failure of the extrapolation, not of the
fit. A good fit in CR$_g$ therefore does not make \textsc{Generate} usable; its extrapolation
would have to be constrained, for example by learning only the correction to the simulated
density, which is what \textsc{Reweight} does.

\paragraph{The sensitivity of the original study is not reached} With the figure of merit of
Ref.~\cite{Bai:2023yhw}, CWoLa with \textsc{Reweight} reaches 5 at best at $k=3.89$ in the
pseudo-SR, compared with $k=0.84$. The pseudo-SR, with 58,850 events, is about as large as the SR of
Ref.~\cite{Bai:2023yhw} ($7\times10^4$ events), so the difference is likely due to the signal:
the features of the two large-$R$ jets separate the $t$-channel signal from the background only
moderately (autoencoder AUCs of at most 0.82, Fig.~\ref{fig:grid}). Part of this difference may
come from the production of the signal: the dark quarks of Ref.~\cite{Bai:2023yhw} come from a
4~TeV $Z'$, so $\mjj$, one of the features, can still carry information on its mass, whereas
the $t$-channel signal has no mass peak even before smearing. The SR is 24 times smaller, and
even at $k=5$ it contains only 249 signal events, about as many as that SR at $k=0.84$; a
weakly supervised classifier, which learns the signal from its examples, has few to learn from.

\paragraph{Validation is essential} The pseudo-SR was the only place where the failure of
\textsc{Generate} was visible before the SR was examined. Its closure in CR$_g$ was tuned to be
close to that of \textsc{Reweight}, but no choice of hyperparameters made in the training
region can test the extrapolation. A pseudo-SR between CR and SR, chosen so that the signal
contribution is small, tests the extrapolation of each template on real data at a cost of one
additional pass of the background side. We consider it a necessary part of the method.

\subsection{Weakly supervised classifier versus autoencoders}
\label{sec:disc-ad}

The three anomaly detectors were compared with the same data, the same templates, the same
working points and the same treatment of uncertainties, so that they differ only in the score.

\paragraph{No detector is uniformly better} In the pseudo-SR CWoLa is the most sensitive
detector, partly because it starts high: without signal it finds $2.3\,\sigma$. In the SR the
AE is the most sensitive (Sect.~\ref{sec:res-inj}): it starts at $1.9\,\sigma$, below CWoLa,
and gains the most from the signal. In the SR it also separates the signal better than the
WNAE, with a larger maximum SIC for every benchmark and injected $k$. The fixed AE and WNAE
scores give a significance that grows as $k$ times their SIC, whatever the size of the sample.
CWoLa must learn the signal from the $k\sqrt{N}$ signal events among the $N$ data events. For
the 3~TeV benchmark its maximum SIC overtakes that of the autoencoders after about 150 to 250
signal events in the SR and about 1200 in the pseudo-SR, and then keeps growing; for the 2 and
4~TeV benchmarks it stays below that of the better autoencoder up to $k=5$
(Fig.~\ref{fig:bai}). A weakly supervised classifier therefore needs many signal events to
learn from, and a fixed score is the better choice in small samples.

\paragraph{Robustness to the template} CWoLa uses the template in training and finds every
difference between template and data. With the simulation and \textsc{Generate} it found
excesses in the pseudo-SR, where the data are background, up to a false discovery that the
non-closure uncertainty did not prevent (Sect.~\ref{sec:res-pseudo}). Its excess with
\textsc{Generate} in the SR most likely has the same origin (Sect.~\ref{sec:res-sr}). The AE
and WNAE use the template only to set their thresholds, so their false-positive rate depends on
the template only in the tail of a single score, not in five dimensions. In the SR the
autoencoders find at most $0.85\,\sigma$ with the simulation and \textsc{Generate};
\textsc{Generate} in particular contains far more high-score events than the data. A template
with too few high-score events produces false excesses instead: in the pseudo-SR,
\textsc{Generate} has too few events at the tightest WNAE working points, and the WNAE finds
$Z_{\mathrm{loc}}=2.40$, far below the false discovery of CWoLa with the same template. The
model independence of the autoencoders is also limited: their score measures the distance from
the CR$_g$ data, and with \textsc{Reweight} the SR data themselves are at 1.86 and
$0.34\,\sigma$ without any signal.

\paragraph{AE versus WNAE} The normalization of the WNAE is meant to prevent an AE from
reconstructing anomalies well. Here the plain AE gives the better score. In the SR it separates
signal from background better than the average of 5 WNAE trainings for 50 of the 54 models and
gains more significance from the injected signal, and in the pseudo-SR it is better for 51
models. The AE is a single training, however, and single WNAE trainings differ in AUC by up to
0.29 for the same model (Sect.~\ref{sec:res-grid}), so the ranking of the two may change with
the training. With five features the latent space is small (three dimensions), and the advantage
of the WNAE reported for the larger input of Ref.~\cite{Eble:2025thesis} cannot be fully tested
here.

\paragraph{Stability of the training} Both learned scores depend on the random seed of their
training more than their stated uncertainties suggest. With one assignment of the events to
folds, the CWoLa test with \textsc{Reweight} in the SR gives $Z_{\mathrm{glob}}$ between 0.56
and 2.93 over 40 assignments with different seeds (standard deviation 0.61). Averaging the
out-of-fold scores over 10 assignments does reduce it: independent averages give between 1.54
and 2.26 (standard deviation 0.30), and their scores of the data events have correlations of
0.98--0.99, against 0.76--0.91 for single assignments. A spread of a few tenths remains,
because the test depends on the 20 to 25 data events selected at $\epsilon=0.5\%$, whose local
significance ranges from 1.7 to 2.8 between averages: the two averages of 20 assignments give
1.75 and 2.61, and the average of all 40 gives 2.18. The template adds to the spread: 5 seed
sets that retrain the \textsc{Reweight} ensemble as well give between 0.36 and 1.65, all below
the value of the analysis. For the WNAE, the result of a single training depends on its seed
(Sect.~\ref{sec:res-grid}), and the epoch with the lowest validation $W_1$ ranges from 19 to
204, so a comparison based on one training is not conclusive. We have one average of 5
trainings and cannot measure its remaining spread, and the AE is trained once. We therefore
recommend averaging a CWoLa test over several fold assignments, averaging many trainings for
every other learned component, the background templates included, and quoting the spread over
independent averages and seed sets.

\section{Conclusions}
\label{sec:conclusion}

We applied the \textsc{Reweight} and \textsc{Generate} background extrapolation of Bai,
Mastandrea and Nachman~\cite{Bai:2023yhw} to 36.1~fb$^{-1}$ of ATLAS Open Data, with the event
selection of the ATLAS search for non-resonant semi-visible jets, and compared a weakly
supervised classifier with an autoencoder and a Wasserstein normalized autoencoder as anomaly
detectors. The full chain was validated in a pseudo-SR on real data before the SR was examined.

\textsc{Reweight} carries over to real data: it corrects the shapes of the simulation and
passes the background-only test in the pseudo-SR, but a normalization taken from a CR dominated
by another process does not extrapolate into the SR. \textsc{Generate} closes in the CR but
produces a false discovery in the pseudo-SR, so a background template must be validated outside
its training region before it is used. With \textsc{Reweight}, the SR data are compatible with
the background-only hypothesis for all three detectors. The sensitivity reported in
Ref.~\cite{Bai:2023yhw} is not reached for the $t$-channel models. Which detector is best
depends on the size of the sample: CWoLa in the large pseudo-SR, a fixed autoencoder score in
the small SR. Tests with learned scores depend on the seeds of their training and must be
averaged over seeds, for CWoLa also over fold assignments, with the remaining spread quoted.

\paragraph{Limitations} The simulation is used without lepton, jet-vertex-tagger and
$b$-tagging scale factors, and the systematic uncertainties of the ATLAS search, which weaken
its limits by about 25\%~\cite{ATLAS:2023swa}, are not evaluated; the signal yields carry no
uncertainty. The theory uncertainties can be evaluated from the scale and PDF weights stored in
PHYSLITE; the experimental ones require the ATLAS calibration tools. Some object definitions
are approximated (Sect.~\ref{sec:selection}), the lepton isolation working points of the ATLAS
search are not known, and the $b$-tagging working point has not been validated against the
official calibration. The detector response of the signal is validated in closure tests on
simulated SM jets but not with data. The trigger efficiency of the signal is taken as one; in
data and simulation it exceeds 99\% already at $\met>250$~GeV, far below the SR requirement.

\begin{acknowledgements}
We appreciate correspondence and conversations with Zach Marshall (for essential guidance
on the ATLAS Open Data), Kehang Bai (for answering many questions about
Ref.~\cite{Bai:2023yhw}, on which this work is based), Andy Buckley and Dmitri
Konstantinov (for support with \textsc{Rivet}), Myles Allen Zosa (for access to the
high-performance computing resources of the National Institute of Physics, used in the early
stages of this work), Joseph Bunao and Jaren Ryan Rex (for initial discussions on the
machine-learning methods), and Nicko Angelo Rabang (for useful discussions on this work). We
acknowledge the work of the ATLAS Collaboration to record or simulate, reconstruct, and
distribute the Open Data used in this paper, and to develop and support the software with which
it was analysed. This work is not a result of the ATLAS Collaboration; neither ATLAS nor CERN
endorse any works, scientific or otherwise, produced using these data. FLJ acknowledges the
support of the Department of Science and Technology (DOST) and the National Institute of
Physics, University of the Philippines Diliman. MF acknowledges the Office of the Chancellor of the University of the Philippines Diliman,
through the Office of the Vice Chancellor for Research and Development, for funding support through
the Outright Research Grant (242417 ORG).
\end{acknowledgements}

\noindent\textbf{Data Availability Statement} This manuscript has associated data in a data
repository. [Authors' comment: The collision data and the simulated background samples are
available on the CERN Open Data
Portal~\cite{ATLAS:OpenData2015,ATLAS:OpenData2016,ATLAS:OpenDataMCEW,ATLAS:OpenDataMCQCD,ATLAS:OpenDataMCTop},
and the limits of the ATLAS search on HEPData~\cite{hepdata.144506.v1}.]

\medskip

\noindent\textbf{Code Availability Statement} This manuscript has associated code/software in a
data repository. [Authors' comment: The tool that tests a dark-sector model against the stored
templates, anomaly detectors and score thresholds of this analysis is available at
\url{https://github.com/sherkaicode/opendata-svj-recast}.]

\bibliographystyle{spphys}
\bibliography{references_v2}

\end{document}